\documentclass[final,12pt]{elsarticle}

\biboptions{numbers,sort&compress}
\usepackage{amssymb}
\usepackage{amsmath}

\usepackage[utf8]{inputenc}
\usepackage[T1]{fontenc}
\usepackage[english]{babel}

\usepackage{multirow}
\usepackage{adjustbox}
\usepackage{booktabs}
\usepackage{longtable}
\usepackage{siunitx}
\usepackage{seqsplit}
\usepackage{rotating}

\usepackage{natbib}
\usepackage{hyperref}
\usepackage{lineno}
\usepackage[dvipsnames]{xcolor}

\defcitealias{lhaasomrk4212026}{The LHAASO Collaboration, 2026}
\defcitealias{hessEBL2013}{The H.E.S.S. Collaboration, 2013}
\defcitealias{hessM87}{The H.E.S.S. Collaboration, 2024}

\journal{Computer Physics Communications}

\begin{document}


    \begin{frontmatter}
    
        \title{Invoking a wizard to search for DM-RELICs in the Galaxy and clusters of galaxies}
    
        \author[1,2]{Sergio Hernández-Cadena}
        \ead{shkdna@sjtu.edu.cn}

        \author[3]{Arlette Melo Galindo}
        \ead{arlettemega@gmail.com}
                
        \author[3,4]{Miguel Á. Sánchez-Conde}
        \ead{miguel.sanchezconde@uam.es}

        \author[1,2,5]{Hao Zhou}
        \ead{hao@sjtu.edu.cn}

        \affiliation[1]{organization={Tsung Dao Lee Institute, Shanghai Jiao Tong University},
                    city={Shanghai},
                    postcode={201210},
                    country={China}}

        \affiliation[2]{organization={State Key Laboratory of Dark Matter Physics},
                    city={Shanghai},
                    postcode={201210},
                    country={China}}
        \affiliation[3]{organization={Instituto de Física Teórica UAM-CSIC, Universidad Autónoma de Madrid}, 
                    addressline={C Nicolás Cabrera, 13-15}, 
                    city={Madrid},
                    postcode={28049}, 
                    country={Spain}}
                    
        \affiliation[4]{organization={Departamento de Física Teórica, M-15, Universidad Autónoma de Madrid},
                    city={Madrid},
                    postcode={E-28049}, 
                    country={Spain}}
        \affiliation[5]{organization={School of Physics and Astronomy, Shanghai Jiao Tong University},
                    city={Shanghai},
                    postcode={201210},
                    country={China}}

        \begin{abstract}
            We introduce \texttt{elf-Danna-Galac} to search for DM-RELICs: the Reprocessed Emission from Lingering Injected Charged particles,  produced by the propagation and interactions of electrons injected from the annihilation or decay of WIMP dark matter (DM) into different astrophysical systems. We present the results of using this CRpropa plugin to estimate the contribution of this component to the photon flux induced by DM annihilation and decay in nearby galaxy clusters. We consider only the propagation of the electrons in a turbulent magnetic field and their inverse Compton scattering off CMB photons. 
            We observe that for a candidate with a mass of 100 TeV, the expected luminosity scales with the DM halo mass and contributes to gamma rays with energies around several hundreds of GeV and below, where the flux is larger than the prompt DM emission usually considered in indirect DM searches. We conclude that including the contribution to the flux of this DM-induced electron population is critical for future indirect DM searches and is expected to have a relevant impact on the derivation of DM constraints in the absence of DM signals, improving them significantly, not only for leptonic channels.
        \end{abstract}
        
    \end{frontmatter}
    
    \section{Introduction}\label{sec:intro}

    While dark matter (DM) has been proven through gravitational and cosmological probes \cite{1970ApJ...159..379R,1937ApJ....86..217Z,weak_lensing,2020A&A...641A...6P,2004ApJ...606..819M,barsodeConstraintsCompactDark2024,nierenbergJWSTLensedQuasar2024,vegettiStrongGravitationalLensing2024,calabreseAtacamaCosmologyTelescope2025,camphuisSPT3GD1CMB2026,syloslabiniGeneralizedRotationCurves2024,adameDESI2024VI2025,francoProbingLargescaleStructures2025} as a component that dominates the dynamics and evolution of the Universe \cite{Bertone_2005}; the nature of the DM is still an open quest of modern physics. Typically, it is assumed that a new non-baryonic kind of particle appearing in extensions to the Standard Model explains what the DM is. One of those theoretically well-motivated candidates is the Weakly Interacting Massive Particle (WIMP, $\chi$), predicted to be thermally produced in the early Universe and to have survived until today with a density that matches the relic density  estimated from the temperature fluctuations of the Cosmic Microwave Background (CMB) photon field and consistent with the $\Lambda$CDM cosmology (the WIMP miracle) \cite{Bertone_2005,Taoso_2008,PhysRevD.86.023506,arcadiWaningWIMPReview2018,anWhatDoesCosmology2022}.

    In order to constrain the fundamental properties of WIMPs and find additional evidence to the DM, experimental efforts to search for induced signals by interactions of WIMPs with the Standard Model sector have been done in the last decades \cite{Bertone_2005,Taoso_2008,arcadiWaningWIMPReview2018,xiaProgressProspectsUnderground2026,DarkSectorSearches2025,millerGravitationalWaveProbes2026}. Among the different detection approaches, indirect DM searches in astrophysical contexts seek to isolate photon, neutrino and cosmic rays signatures obtained from the annihilation and decay of WIMPs \cite{bringmannGAMMARAYSDARK2011,conradIndirectDarkMatter2017,gaskinsReviewIndirectSearches2016}. While neutrino astronomy is rising as a tool to explore the Cosmos \cite{arguellesDawnNeutrinoAstronomy2025}, gamma rays (photons with energies in the range from GeV to PeV) continue to be  the standard messenger to search for signals induced from the annihilation and decay of WIMPs in the nearby Universe \cite{2015PhRvL.115w1301A,2023dimauro,galactic_center,S_nchez_Conde_2011,Ackermann_2015_clusters,schiavone_2026,boehmLHAASOGalacticPlane2026,caoConstraintsUltraheavyDark2024,alfaroSearchSignaturesDark2026,abeSearchGammaRaySpectral2023,abdallahSearchRayLine2018,fosterSearchDarkMatter2023,acharyyaIndirectSearchDark2024}.

    Usually, the expected gamma-ray flux obtained from the annihilation and decay of WIMPs only considers photons as final stable products (primary DM-induced photon component, DMiP-I) \cite{bringmannGAMMARAYSDARK2011}; contributions due to particle propagation are now being incorporated in the calculation of the total flux \cite{cirelliIndirectSearchesRealistic2026,aravinthanModelingDarkMatter2025,martinezlopezImpactGammarayPropagation2026}. This study explores the contribution to the expected photon flux from the propagation of other stable charged particles (DMiC-I) that should be injected together with the DMiP-I. The DMiC-I particles may interact with other particles and the different astrophysical environments hosted by a DM halo (magnetic and radiation fields). The secondary contribution to the photon flux (DMiP-II) obtained from the propagation of DMiC-I particles would have energies ranging from radio up to the maximum energy available from the annihilation or decay of WIMPs, and be used as additional components to constrain the properties of WIMPs and other DM candidates.

    This DMiP-II component may play a role in resolving problems that have remained unresolved for decades. One example is the origin of the large-scale emission observed at radio wavelengths in almost all clusters of galaxies \cite{van_Weeren_2019,vazzaSeedingCosmicRay2024,rajpurohitRadialProfilesRadio2025}. Radio halos are the result of electrons propagating in the Intra-Cluster Medium (ICM) \cite{Feretti_2004,wienerCosmicRayStreaming2013,wittorCosmicRayAccelerationMagnetic2023}. However, the origin of this component is still under debate. A scenario in which the required electron population results from the interaction of a relativistic Cosmic Ray (CR) proton component \cite{ensslinCosmicRayTransport2011,brunettiProbingOriginGiant2012,nishiwakiLowInjectionRate2025} has been investigated by several observatories \cite{ahnenDeepObservationNGC2016,keshetGalaxyclusterstackedFermiLATPart2025,perez-romeroSearchCosmicrayInduced2025}. Nevertheless, no unambiguous  detection of an extended gamma-ray emission in galaxy clusters has been achieved to date, thereby constraining the CR population to  less than $1\%$ of the total energy density and making radio observations increasingly challenging to explain \cite{osingaProbingParticleAcceleration2024,marchegianiConstraintsMagneticField2026}. More observations and detailed theoretical models are needed to separate and investigate the different contributions to the diffuse emission in galaxy clusters \cite{vanweerenMeerKATObservationsAbell2026}.
    
    On the other hand, the DMiP-II would naturally explain the radio emission and the lack of TeV gamma-ray flux if a WIMP with mass at the GeV scale is considered. Our scenario should also predict additional emission features in the same order of magnitude as the usual DMiP-I, which may be probed on Galactic scales.

    In this work, we introduce \texttt{elf-Danna-Galac} (ELectron Flux induced by Dark matter ANNihilation And decay in the GALAxy and Clusters of galaxies\footnote{The code is available in the public Github repository \url{https://github.com/sergiohcdna/elf-danna-galac}}), a `wizard' to help search for the DM-RELICs (DM-induced Reprocessed Emission from Lingering Injected Charged particles)
    hidden in the Universe. The elf-Danna-Galac plugin will serve as a tool to estimate the expected photon flux resulting from the propagation of electrons and positrons injected in a DM halo.
    To this end, \texttt{elf-Danna-Galac} makes use of CRpropa \cite{Alves_Batista_2022}, a publicly available framework for the propagation of high-energy particles in Galactic and extragalactic environments, to follow the propagation and interactions of the DM-induced electrons and positrons within the halo. The main aspects of CRpropa relevant for this work are briefly described in Section \ref{sec:icm_propagation}.
    The paper is organized as follows. We first present the modeling of DM halos (Section \ref{sec:dm_modeling}) and their substructure (Section \ref{sec:sh_population}). Next, we describe the spectra of the electrons and positrons obtained from the annihilation or decay of WIMPs (Section \ref{sec:dm_spectrum}) and introduce the  probability density functions (PDFs) that describe the spatial morphology of the DMiC-I injection rate (Section \ref{sec:dm_injection}). We briefly describe some aspects of CR propagation in the ICM of galaxy clusters and their implementation in CRpropa (Section \ref{sec:icm_propagation}). All the previous calculations are integrated in \texttt{elf-Danna-Galac}, see Section \ref{sec:elfdannagalac}. We make a detailed description of the different calculations implemented, from configuring a DM halo (Section \ref{sec:wizard_dmhalo}), populating the halo with substructure (Section \ref{sec:wizard_subhalo}); to the calculation of the spatial grids to describe the magnetic field (Section \ref{sec:bfield_grid}) and the PDFs used for injection of particles (Section \ref{sec:dmpdfs}). In Section \ref{sec:perseus}, we show a first science case example of the use of \texttt{elf-Danna-Galac} to derive the expected spectral energy distribution (SED) from DM annihilation and decay of WIMPs in a Perseus-like galaxy cluster. Afterwards, in Section \ref{sec:DMrelation}, we present the expected DM luminosity for a sample of galaxy clusters with masses between $10^{14}~M_\odot$ and $10^{15}~M_\odot$. The aim is to ascertain whether the resulting DMiP-II emission scales with the mass of the cluster, and whether propagation in the ICM alters this scaling relation. 

    \section{Modeling of a DM halo}\label{sec:dm_modeling}

    We assume that DM halos are spherical and described by a saturated Navarro-Frenk-White (NFW) \cite{1997NFW} density profile given by:

    \begin{equation}\label{eq:rho_nfw}
        \rho(r) = \begin{cases}
            \frac{\rho_s~r_s^3}{r~(r_s+r)^2} & \text{if } r > r_\text{sat} \\
            \rho_\text{sat} & \text{if } r \leq r_\text{sat}
        \end{cases},
    \end{equation}
    where $r$ is the distance to the center of the halo, $r_s$ is a characteristic scale radius, and $r_\text{sat}$ is a saturation radius. $\rho_s$ is the scale density with $4\rho(r=r_s) = \rho_s$, and $\rho_\text{sat}$ is the density reached at the saturation radius. The saturation radius can be computationally, observationally or theoretically driven. For example, the NFW profile has a divergence when $r = 0$ that can be avoided if a saturation density is introduced, in which case  
    $\rho_\text{sat}$ is defined as the density  where the energy density associated to DM and the annihilation rate of DM are balanced. Following \cite{berezinskyDistributionDarkMatter1992,huttenCLUMPYV3Ray2019}, the saturation density is:

    \begin{equation}
        \rho_\text{sat} = 3 \times 10^{18} ~ \frac{m_\chi}{100~\text{GeV}} ~ \bigg(\frac{10^{-26}~\text{cm}^3~\text{s}^{-1}}{\langle\sigma_\chi~v\rangle}\bigg)~M_\odot~\text{kpc}^{-3},
    \end{equation}
    where $m_\chi$ is the mass of the WIMP candidate, and $\langle\sigma_\chi v\rangle$ is the thermally averaged annihilation cross section of WIMPs. For the NFW profile, the saturation radius can be computed as $r_\text{sat} = r_s~\rho_s / \rho_\text{sat}$. In most cases, the saturation radius is too small ($r_\text{sat}\thicksim10^{-4}~\text{pc}$ for a halo with a mass of $10^{14}~M_\odot$) compared to the resolution of CR propagation (from $\thicksim0.01~\text{pc}$ to $\thicksim10~\text{pc}$ \cite{Alves_Batista_2022,evoliCosmicrayPropagationDRAGON22017,porterGALPROPCosmicrayPropagation2022}) and N-body simulation (from $\thicksim0.1~\text{kpc}$ \cite{gaoPhoenixProjectDark2012} to $\thicksim5/h~\text{kpc}$ \cite{klypinMultiDarkSimulationsStory2016}) codes. Then, a saturation radius of the same order of magnitude as the minimum length scale in the code is more suited for computation purposes.

    A DM halo is also described by the concentration parameter $c=R_{200}/r_s$, where $R_{200}$ is the radius where the density is $\Delta=200$ times higher than the critical density of the Universe $\rho_\text{crit}$ and $\Delta$ is referred to as the overdensity parameter. A scale relation between the mass of the DM halo and its concentration is derived from cosmological simulations. In this work, we adopt the mass-concentration relation from \cite{10.1093/mnras/stu1014} for field halos, which was derived from simulations above $\thicksim10^5~M_\odot$ and then extrapolated down to the minimum expected DM halo mass, of the order of $10^{-6}~M_\odot$ or less \cite{10.1093/mnras/stu1014}, by making use of $\Lambda$CDM theory arguments.
    
    \subsection{Subhalo Population}\label{sec:sh_population}

    Following N-body cosmological simulations of a cold DM universe, DM halos are also hosts to small substructures \cite{diemandDarkMatterSubstructure2007,diemandFormationEvolutionGalaxy2007,diemandClumpsStreamsLocal2008,springelAquariusProjectSubhaloes2008,croftDarkMatterHalo2012,hundeCaughtCosmicWeb2025,xuAbundancePhasespaceDistribution2025}. A subhalo is described by its radial position within the host halo $r_\text{sub}$, its mass $m_\text{sub}$, and its concentration $c_\text{sub}$ \cite{strefModelingDarkMatter2017,Facchinetti_2022}. However, providing an individual description of the subhalos is not easy due to their expected large number; therefore,  a statistical approach is more suitable \cite{strefModelingDarkMatter2017,Facchinetti_2022,jiangStatisticsDarkMatter2016,andoHaloSubstructureBoosts2019}. The probability of having $n_\text{sub}$ subhalos in the spherical volume $\Delta V$, in the  mass interval $\Delta m_\text{sub}$ and in the concentration range $\Delta c_\text{sub}$ is \cite{strefModelingDarkMatter2017}:

    \begin{equation}\label{eq:dndvdndmdndc}
        \begin{split}
            \frac{{\rm d}n_\text{sub}}{{\rm d}V~{\rm d}m_\text{sub}~{\rm d}c_\text{sub}} \Delta V~\Delta m_\text{sub}~\Delta c_\text{sub} = & \frac{N_\text{sub}}{\kappa} \frac{{\rm d}n_\text{sub}}{{\rm d}V} \Delta V \\
            & \times \frac{{\rm d}n_\text{sub}}{{\rm d}m_\text{sub}} \Delta m_\text{sub} \\
            & \times \frac{{\rm d}n_\text{sub}}{{\rm d}c_\text{sub}}\left(r_\text{sub},m_\text{sub}\right)\Delta c_\text{sub},
        \end{split}
    \end{equation}
    where we assumed that the different PDF functions are separable. $N_\text{sub}$ is the total number of subhalos embedded in the host halo, and $\kappa$ is a normalization factor.

    Although tidal effects and disruption could influence the position of the subhalos; e.g. \cite{nagaiRadialDistributionGalaxies2005,hanUnifiedModelSpatial2016,webbHighresolutionSimulationsDark2020,salvador-soleAccurateComprehensiveApproach2021,aguirre-santaellaSheddingLightLowmass2022,stuckerTidalStrippingAdiabatic2023,aguirre-santaellaViabilityLowmassSubhaloes2024,xuAbundancePhasespaceDistribution2025,aguirre-santaellaNewInsightsLowmass2025,porras-bedmarImpactBaryonsPopulation2026}, we will assume that the probability to find $n_\text{sub}$ in the differential volume ${\rm d}V$ follows the DM density profile of the host halo:

    \begin{equation}\label{eq:dndV}
        \frac{{\rm d}n_\text{sub}}{{\rm d}V} = \frac{\rho(r)}{M_{200}},
    \end{equation}
    with $M_{200}$ the mass of the host halo enclosed up to the radius $R_{200}$. We also refer to $M_{200}$ as the total, `virial' mass of the DM halo. Other works take into account disruption effects towards the center of the host halo, effectively reducing the number of subhalos in that region \cite{strefModelingDarkMatter2017,Facchinetti_2022,runburgConstrainingDarkMatter2022}. The impact of such effects will be considered in future works.

    The subhalo mass function (SHMF) gives us the probability of finding $n_\text{sub}$ subhalos in the differential interval ${\rm d}m_\text{sub}$. We will assume that this quantity follows a power law in $m_\text{sub}$ with index $\alpha_m$ estimated from N-body simulations \cite{springelAquariusProjectSubhaloes2008,maciejewskiBoundUnboundSubstructures2011,hellwingCopernicusComplexioHighresolution2016}:

    \begin{equation}\label{eq:dndm}
        \frac{{\rm d}n_\text{sub}}{{\rm d}m_\text{sub}} \propto \left(m_\text{sub}\right)^{\alpha_m}.
    \end{equation}
    
    Typically, the spectral index $\alpha_m$ adopts values between $-1.9$ \cite{gaoSubhaloPopulationsLCDM2004} and $-2.0$ \cite{maciejewskiBoundUnboundSubstructures2011}; we adopt as default the value of $-1.9$.
    
    The probability of a subhalo having a concentration parameter $c_\text{sub}$ is given by a log-normal distribution of width $\sigma_\text{c}$ \cite{bullockProfilesDarkHaloes2001,Molin_2017}:
    \begin{equation}\label{eq:dndc}
        \frac{{\rm d}n_\text{sub}}{{\rm d}c_\text{sub}} = \frac{1}{c\sqrt{2\pi\sigma_\text{c}^2}}\times\exp{\left[-\left(\frac{\ln c_\text{sub} - \ln \bar{c}(r_\text{sub}m_\text{sub})}{\sqrt{2}\sigma_\text{c}}\right)^2\right]},
    \end{equation}
    with $c_\text{sub}$ the concentration of the subhalo, and $\bar{c}(r_\text{sub},m_\text{sub})$ the  mean concentration of the subhalo assuming that it is not embedded in the host halo \cite{Molin_2017,andoHaloSubstructureBoosts2019,ibarraImpactSubstructureLocal2019}. The mean concentration and the scatter (Eq. \ref{eq:dndc}), are estimated from the subhalo mass -- concentration ($m_\text{sub}-c_\text{sub}$) relation detailed in \cite{Molin_2017}. This scale relation is only valid for subhalos and also considers the effect of tidal effects in the concentration of subhalos, then it is a function of the position $r_\text{sub}$ of the subhalo in the host halo without changing the spatial distribution of subhalos that is still assumed to follow the DM density profile of the host halo. 

    We can estimate the radial numerical density of subhalos as \cite{strefModelingDarkMatter2017}:

    \begin{equation}
        \frac{{\rm d}n_\text{sub}}{{\rm d}r_\text{sub}} =  \frac{N_\text{sub}}{\kappa}\times\int {\rm d}\Omega~r^2~\frac{{\rm d}n_\text{sub}}{{\rm d}V}~\int {\rm d}m_\text{sub}~{\rm d}c_\text{sub}~\frac{{\rm d}n_\text{sub}}{{\rm d}m_\text{sub}}~\frac{{\rm d}n_\text{sub}}{{\rm d}c_\text{sub}}.
    \end{equation}

    In the same way, the density associated to subhalos $\rho_\text{sh}$ and the total mass in the form of subhalos $m_\text{sh}$ are:

    \begin{align}
        \rho_\text{sub} & = \frac{N_\text{sub}}{\kappa}\times\frac{{\rm d}n_\text{sub}}{{\rm d}V} \int {\rm d}m_\text{sub}~{\rm d}c_\text{sub}~m_\text{sub}~\frac{{\rm d}n_\text{sub}}{{\rm d}m_\text{sub}}~\frac{{\rm d}n_\text{sub}}{{\rm d}c_\text{sub}}, \label{eq:rho_sub} \\
        m_\text{sh} & = \frac{N_\text{sub}}{\kappa}\times\int {\rm d}r~{\rm d}\Omega~r^2~ \frac{{\rm d}n_\text{sub}}{{\rm d}V} \int {\rm d}m_\text{sub}~{\rm d}c_\text{sub}~m_\text{sub}~\frac{{\rm d}n_\text{sub}}{{\rm d}m_\text{sub}}~\frac{{\rm d}n_\text{sub}}{{\rm d}c_\text{sub}}. \label{eq:total_m_sh}
    \end{align}
    
    Typically, $m_\text{sh}$ is represented as a fraction of the total mass of the host DM halo \cite{diemandClumpsStreamsLocal2008,giocoliMergerTreeMicrosolar2009,jiangStatisticsDarkMatter2017}:

    \begin{equation}\label{eq:fsub}
        m_\text{sh} = f_\text{sub}\times M_{200}.
    \end{equation}

\begin{figure}[ht]
        \centering
        \includegraphics[width=0.75\linewidth]{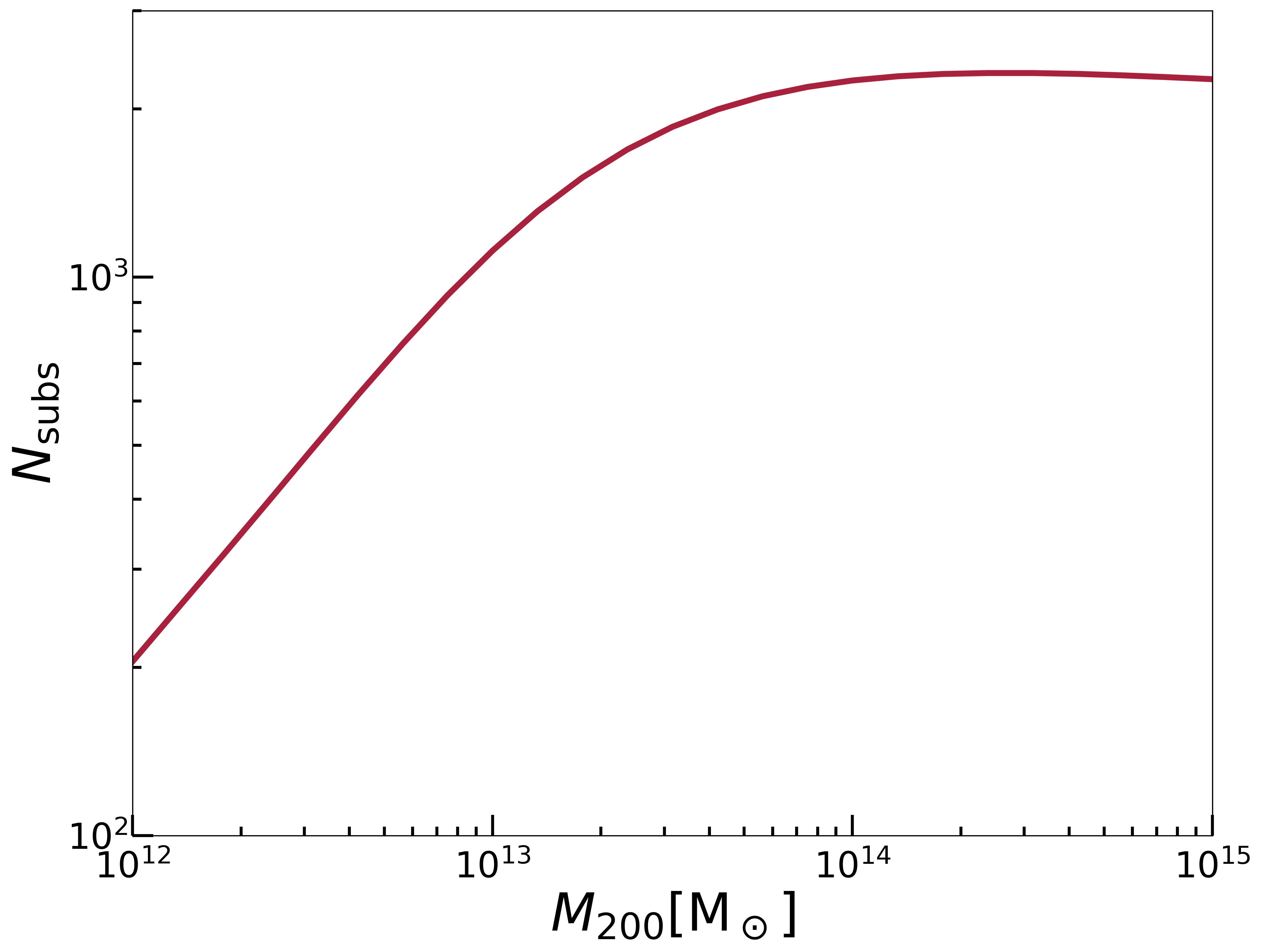}
        \caption{Number of subhalos as a function of the mass of the host halo. The calculation of $N_\text{sub}$ is performed for DM subhalos with masses between $10^8M_\odot$ and $0.01M_{200}$. We assume that the total mass in the form of subhalos represents 11\% of the total mass of the host halo.}
        \label{fig:nsubs}
    \end{figure}

    Using the normalization condition for the PDF in Eq. \ref{eq:dndvdndmdndc} and Eq. \ref{eq:fsub}, we can properly estimate the subhalo population in a DM halo. We assume that the SHMF is defined only for masses between $10^{8}M_\odot$ and one percent of the total mass of the host halo ($0.01~M_{200}$), while the total subhalos mass $m_\text{sh}$ represents $f_\text{sub}=0.11$ of the host halo mass, $M_{200}$ \cite{diemandDarkMatterSubstructure2007,diemandFormationEvolutionGalaxy2007,gaoStatisticsSubhaloAbundance2011}. This yields a total number of $\approx2316$ substructures for a host halo with a mass $\thicksim3.5\times10^{14}~M_\odot$, similar to the number of members observed in massive clusters of galaxies \cite{springelPopulatingClusterGalaxies2001,ferrareseNextGenerationVirgo2026,jimenez-tejaDeepViewIntracluster2025,komiyamaPhotometricSpectroscopicStudy2002,chenIntrinsicMassRichness2024}; and around $\thicksim205$ substructures for a halo with a mass $M_{200}\thicksim10^{12}~M_\odot$, in agreement with current estimations of the total number of satellites in the vicinity of the Milky Way \cite{tanDELVEMilkyWay2026,dekkerWarmDarkMatter2022,newtonTotalSatellitePopulation2018,tollerudHundredsMilkyWay2008}. See Figure \ref{fig:nsubs}.

    Following the usual convention \cite{strefModelingDarkMatter2017,Facchinetti_2022,andoHaloSubstructureBoosts2019}, the saturated NFW profile of Eq. \ref{eq:rho_nfw}, fully determined by $M_{200}$ and the concentration $c$, describes the total DM density profile of the host halo, $\rho(r)$, including the contribution of its substructure. Once the subhalo population is set (Eqs. \ref{eq:dndvdndmdndc}--\ref{eq:fsub}), the smooth component of the halo is obtained as the difference between the total profile and the density associated with subhalos (Eq. \ref{eq:rho_sub}):

    \begin{equation}
        \rho(r) = \rho_\text{sub} + \rho_\text{smooth}.
    \end{equation}
    
   This smooth component is the one used to compute the spatial injection probability of DM-induced particles over the halo volume, while the contribution of the subhalos is included individually as point-like sources (see Sections \ref{sec:wizard_subhalo} and \ref{sec:dmpdfs}).

    \subsection{Spectrum of the injected particles}\label{sec:dm_spectrum}

    The spectrum of particles obtained per annihilation or decay $\frac{{\rm d}N_i}{{\rm d}E_i}$ depends on the underlying theory used to explain the nature of the WIMP candidate \cite{arina2023cosmixscosmicmessengerspectra,marcocirelliPPPC4DM2011,bringmannDarkSUSY6Advanced2018,jueidImpactQCDUncertainties2023,dimauroNailingTheoreticalUncertainties2025}. Here, we assume a generalized approach where the annihilation or decay branches are 1 for one specific channel and 0 for all the other possibilities. We use \texttt{cosmiXs} \cite{arina2023cosmixscosmicmessengerspectra} to estimate the spectrum for WIMPs with masses in the range from $5~\text{GeV}$ up to $100~\text{TeV}$ considering the annihilation/decay channels to electrons, $\tau$ leptons, $W$ bosons, and $b$ quarks.

    \subsection{DM-induced total injection rate and luminosity}\label{sec:dm_injection}

    Assuming the annihilation of WIMPs, the total injection rate of particles in a DM halo of mass $M_{200}$ and DM density $\rho(r)$ is \cite{arcadiWaningWIMPReview2018,Bertone_2005,marcocirelliPPPC4DM2011,bringmannDarkSUSY6Advanced2018,liSimplifiedDarkMatter2017,roddListeningUniverseIndirect2018,jungmanSupersymmetricDarkMatter1996}:

    \begin{equation}\label{eq:anna_injection}
        Q_i^\text{ann} = \int_{\Delta V} \int_{E_\text{min}}^{E_\text{max}} {\rm d}V~{\rm d}E_i \frac{\rho^2(r)}{m_\chi^2}~\langle\sigma_\chi v\rangle~\frac{{\rm d}N_i^\text{ann}}{{\rm d}E_i},
    \end{equation}
    where $\frac{{\rm d}N_i^\text{ann}}{{\rm d}E_i}$ is the differential number of the i-th species in the energy range from $E_\text{min}$ to $E_\text{max}$. $Q_i$ has units of number of particles per unit of time. In the case of decay, the injection rate of the i-th species is \cite{marcocirelliPPPC4DM2011,bringmannDarkSUSY6Advanced2018,roddListeningUniverseIndirect2018}:

    \begin{equation}\label{eq:decay_injection}
        Q_i^\text{decay} = \int_{\Delta V} \int_{E_\text{min}}^{E_\text{max}} {\rm d}V~{\rm d}E_i \frac{\rho(r)}{m_\chi}~\tau_\chi^{-1}~\frac{{\rm d}N_i^\text{decay}}{{\rm d}E_i},
    \end{equation}
    where $\tau_\chi$ is the decay lifetime of WIMPs.
    
    Another physical quantity of interest is the total energy deposited by the particles obtained from the annihilation and decay of WIMPs \cite{arcadiWaningWIMPReview2018,andoHaloSubstructureBoosts2019,arina2023cosmixscosmicmessengerspectra,marcocirelliPPPC4DM2011,bringmannDarkSUSY6Advanced2018,jungmanSupersymmetricDarkMatter1996}:
    \begin{align}
        \mathfrak{L}_i^\text{ann} & = \int_{\Delta V} \int_{E_\text{min}}^{E_\text{max}} {\rm d}V~{\rm d}E_i \frac{\rho^2(r)}{m_\chi^2}~\langle\sigma_\chi v\rangle~E_i~\frac{{\rm d}N_i^\text{ann}}{{\rm d}E_i}, \label{eq:anna_luminosity} \\
        \mathfrak{L}_i^\text{decay} & = \int_{\Delta V} \int_{E_\text{min}}^{E_\text{max}} {\rm d}V~{\rm d}E_i \frac{\rho(r)}{m_\chi}~\tau_\chi^{-1}~E_i~\frac{{\rm d}N_i^\text{decay}}{{\rm d}E_i}. \label{eq:decay_luminosity}
    \end{align}

    It is also important to estimate the probability for an annihilation or decay to occur at a given position $\vec{r}$ within the host halo.     In the case of annihilation, the injection probability $\eta_\text{inj}^\text{ann}$ is:

    \begin{equation}
        \eta_\text{inj}^\text{ann}(r) = \frac{\rho^2(r)}{4\pi\int{\rm d}r~r^2\rho^{2}(r)} = \frac{3~\rho^2(r)}{4\pi\rho_s^2~r_s^3\left[1-\frac{1}{(1+c)^3}\right]} \label{eq:anna_pdf},
    \end{equation}
    where, in the last step, we provide the result assuming that the DM halo is not host of a subhalo population and that the DM density profile is not saturated.

    For the case of decay, the decay occurrence or the injection probability $\eta_\text{inj}^\text{decay}$ is:

    \begin{equation}
        \eta_\text{inj}^\text{decay}(r) = \frac{\rho(r)}{4\pi\int {\rm d}r~r^2 \rho(r)} = \frac{\rho(r)}{M_{200}}\label{eq:decay_pdf},
    \end{equation}
    where the normalization factor corresponds exactly to the mass of the host halo. Note that the unit for $\eta_\text{inj}^\text{ann}$ and $\eta_\text{inj}^\text{decay}$ is $V^{-1}$.

    \section{Propagation in the ICM Medium}\label{sec:icm_propagation}

    We are interested in the emission resulting from the propagation and interactions of the electrons and positrons (DMiC-I) injected via the annihilation/decay of WIMPs in a DM halo hosting a cluster of galaxies (DMiP-II component). Propagation of charged particles in clusters of galaxies is an active research field, but there are several uncertainties associated with the density profiles, magnetic strength and turbulence \cite{bossCrescendoOntheflyFokker2022,condorelliImpactGalaxyClusters2023,reichherzerEfficientMicromirrorConfinement2025,ruszkowskiCosmicRayFeedback2023a,brunettiCOSMICRAYSGALAXY2014}. We will simplify the cluster propagation model to show the viability of our modeling and to test \texttt{elf-Danna-Galac}'s skills.

    Our cluster system is described as a spherical DM halo with mass $M_{200}$ and an NFW density profile. The DM halo is located at redshift $z$ and equatorial coordinates $(\alpha,\delta)$, or Cartesian coordinates $(x_\text{DM},y_\text{DM},z_\text{DM})$ derived from the cosmological model. We assume a flat $\Lambda$CDM cosmological model with $\Omega_m=0.3$, $\Omega_b=0.04$, and reduced Hubble constant of $h=0.73$ ($\Lambda$CDM-I). The value of $h$ is based on the parameters used for the $c-M$ scale relation of the subhalo population, see \cite{Molin_2017}.
    
    The system is host to a magnetic field and is filled with photons from the CMB radiation field. The magnetic field has a turbulent component with a root-mean-square (RMS) strength $\langle B\rangle_\text{RMS}$ and central amplitude $B_0$. The amplitude of the magnetic field decreases with the radial distance to the center of the halo following a beta model \cite{Bonafede_2010,bonafedeNonidealMagnetohydrodynamicGadget2011,bhatFluctuationDynamosTheir2013,stuardiIntraclusterMagneticField2021,dolagCorrelationMagneticField2001,kushnirMagneticFieldsCosmic2009,kochInfluenceMagneticFields2003}:

    \begin{equation}\label{eq:magnetic_field}
        B(r) = B_0~\left(1+\frac{r^2}{r_c^2}\right)^{-1.5\eta},
    \end{equation}
    where $r_c$ is a core radius and $\eta$ is an exponent that can be derived from measurements of the magnetic field or from simulations \cite{bonafedeNonidealMagnetohydrodynamicGadget2011,Bonafede_2010,dolagCorrelationMagneticField2001}. The turbulent magnetic field is assumed to have coherence lengths in the range from $l_\text{min} = 20~\text{kpc}$ to $l_\text{max} = 150~\text{kpc}$, values that are in agreement with previous works and simulation studies \cite{Bonafede_2010,stuardiIntraclusterMagneticField2021,choCHARACTERISTICLENGTHSMAGNETIC2009,dolagEvolutionStructureMagnetic2002,berlokPICOClusterProjectPresenting2026}.
    
    As for now, we only consider Inverse Compton (IC) scattering and the diffusion of the electrons through the magnetic field inside the DM halo. Other radiation processes like synchrotron, Bremsstrahlung, and pair annihilation require additional modeling of the ICM gas, and will be included in a future release of \texttt{elf-Danna-galac}.

    \begin{figure}[ht!]
        \centering
        \includegraphics[width=\linewidth]{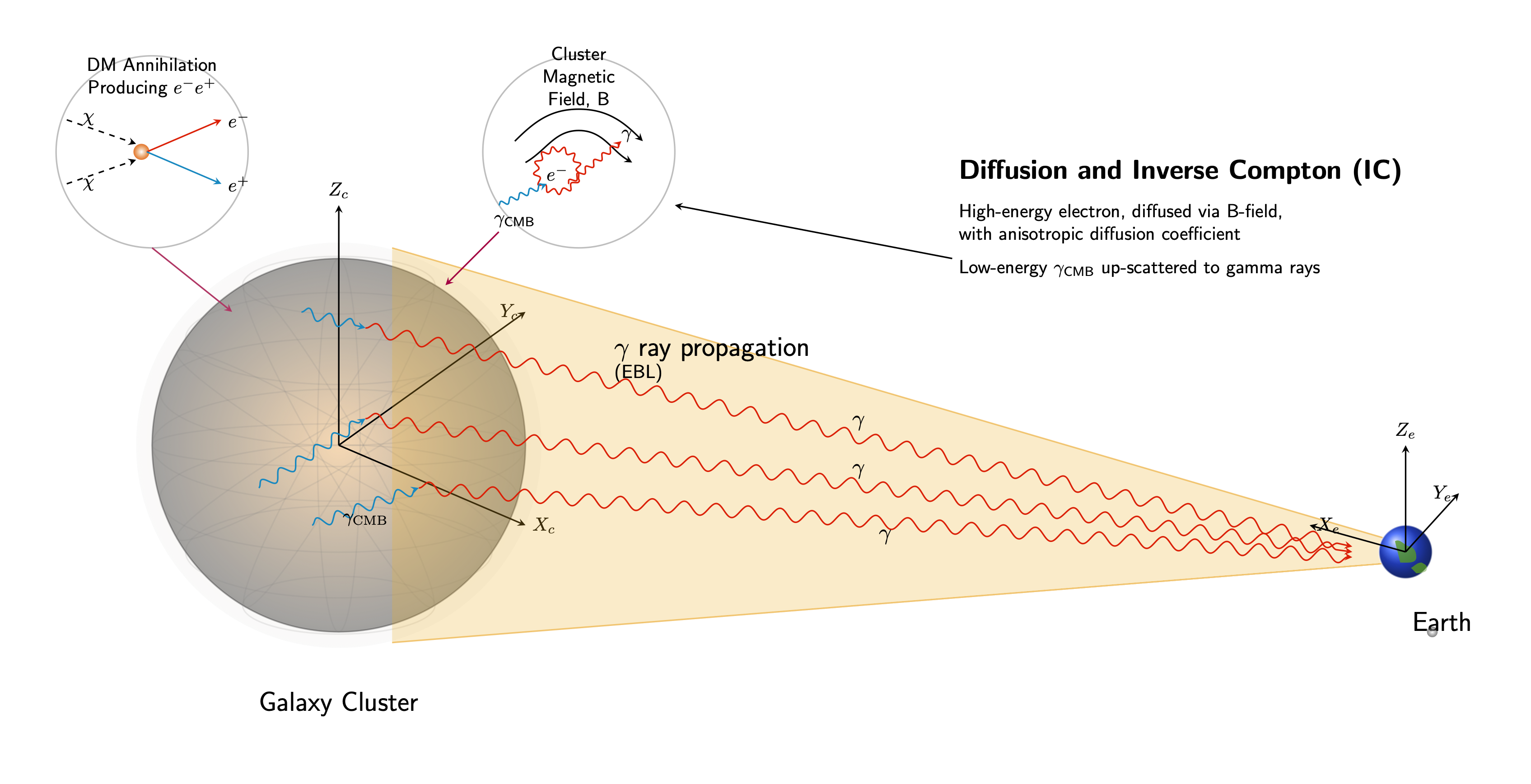}
        \caption{Simulation setup used to estimate the contribution of the DMiP-II component to the total flux induced by the annihilation/decay of DM candidates in a galaxy cluster. Sizes and distances are only for illustrative purposes.}
        \label{fig:simsetup}
    \end{figure}

    In this work, we assume an energy dependent diffusion coefficient $D$ given by a power law with spectral index of $\delta=0.1$ and reference value $D_0=10^{25}~\text{m}^2~\text{s}^{-1}$ at energies of $100~\text{TeV}$ consistent with some estimations of the diffusion coefficient in galaxy clusters \cite{ruszkowskiCosmicRayFeedback2023a,keshetRadioHaloesRelics2023,brunettiCOSMICRAYSGALAXY2014,wienerCosmicRayStreaming2013,rebuscoImpactStochasticGas2005}. We also include an anisotropy of the diffusion tensor with respect to the local magnetic field. In CRpropa, the diffusion tensor is diagonal in the local frame of the magnetic field line, $\hat{D} = {\rm diag}(D_\perp, D_\perp, D_\parallel)$, where $D_\parallel$ is the diffusion coefficient along the field line and $D_\perp = \epsilon\, D_\parallel$ the one perpendicular to it \cite{mertenCRPropa31aLow2017}. Since the diffusion of charged particles across magnetic field lines is expected to be less efficient than along them, values of $\epsilon < 1$ are usually adopted; here we use $\epsilon = 0.1$. Because the magnetic field in our cluster model is purely turbulent, the orientation of the local frame changes on scales of the order of the coherence length of the field, so no global preferred direction is imposed on the transport of the DMiC-I particles. While the value of $\epsilon$ in the ICM is uncertain, we keep this value and leave the study of its impact on the estimated SED for future works.

    The propagation and interactions of the DMiC-I electrons and positrons are computed with CRpropa \cite{batistaCRPropa3Public2016,Alves_Batista_2022}, a publicly available Monte Carlo framework originally developed for the propagation of ultra-high-energy cosmic rays in extragalactic space, and later extended to the Galactic and low-energy regimes. CRpropa has a modular structure: a simulation is assembled from independent modules for propagation, interactions, sources, observers, and output, which act on each simulated particle (candidate) at every propagation step. This design allows us to implement the DM-specific ingredients of our scenario (DM halo, injection probabilities, and magnetic field grids) as a plugin, without modifying the core of the code.
    
    For electrons with energies between $100$~GeV and $100$~TeV in $\mu$G magnetic fields, the Larmor radius, $r_{\rm L} \approx 1~{\rm pc}\,(E/{\rm PeV})(B/\mu{\rm G})^{-1}$, is at most of the order of $0.1$~pc, several orders of magnitude smaller than the minimum coherence length of the turbulent field considered here ($l_{\rm min} = 20$~kpc). The transport of the DMiC-I particles in the ICM is therefore diffusive, and following each trajectory through the Lorentz equation becomes computationally prohibitive over cluster
    scales. Instead, we use the \texttt{DiffusionSDE} module \cite{mertenCRPropa31aLow2017}, which solves the ensemble-averaged Parker transport equation \cite{parkerPassageEnergeticCharged1965}:
    \begin{equation}
        \frac{\partial n}{\partial t} = \nabla \cdot \left( \hat{D}\, \nabla n \right) - \vec{u} \cdot \nabla n + \frac{1}{3} \left( \nabla \cdot \vec{u} \right) \frac{\partial n}{\partial \ln p} + S(\vec{r}, p, t),\label{eq:parker}
    \end{equation}
    where $n$ is the particle density at position $\vec{r}$ with momentum $p$ at time $t$, $\hat{D}$ the spatial diffusion tensor, $\vec{u}$ the advection velocity, and $S$ the source term, given in our case by the DM-induced injection rate and spatial PDFs (Eqs. \ref{eq:anna_injection}--\ref{eq:decay_pdf}). In this work, we neglect advection ($\vec{u}=0$) and momentum diffusion, so that the transport is governed by spatial diffusion, while energy losses are treated by the interaction modules described below. Eq. \ref{eq:parker} is transformed into an equivalent set of It\^{o} stochastic differential equations (SDEs) \cite{straussHitchhikersGuideStochastic2017},
    \begin{equation}
        {\rm d}\vec{r} = \left( \nabla \cdot \hat{D} + \vec{u} \right) {\rm d}t + \sqrt{2 \hat{D}}\, {\rm d}\vec{W}_t, \label{eq:sde}
    \end{equation}
    where ${\rm d}\vec{W}_t$ is a Wiener process with $\langle {\rm d}W_t \rangle = 0$ and $\langle {\rm d}W_t^2 \rangle = {\rm d}t$. Each simulated particle then represents one realization of the stochastic process, and the particle density $n$ is recovered from the ensemble of pseudo-particles. CRpropa integrates Eq. \ref{eq:sde} with an Euler--Maruyama scheme and an adaptive step size \cite{mertenCRPropa31aLow2017}. The diffusion tensor is defined in the frame of the local magnetic field, with a parallel component $D_\parallel$ along the field line and a perpendicular component $D_\perp = \epsilon\, D_\parallel$; the field lines are followed through the turbulent magnetic field grid described in Section \ref{sec:bfield_grid}. The energy dependence of the diffusion coefficient is given by $D_\parallel = D_0\,(E/E_0)^{\delta}$, with the values of $D_0$, $E_0$, and $\delta$ indicated above.

    During propagation, IC scattering of the electrons and positrons off CMB photons is handled by the \texttt{EMInverseComptonScattering} module, which samples the interactions from tabulated rates computed with the full Klein--Nishina cross section \cite{blumenthalBremsstrahlungSynchrotronRadiation1970,heiterProductionPropagationUltrahigh2018,Alves_Batista_2022}. At each interaction, the electron loses energy stochastically and the up-scattered photon is created as a secondary candidate that propagates rectilinearly until it reaches the observer. Because the number of secondary photons grows rapidly, we apply the thinning technique implemented in CRpropa \cite{heiterProductionPropagationUltrahigh2018,Alves_Batista_2022}, in which only a fraction of the secondaries is tracked and each one carries a statistical weight to preserve the total energy budget (see Section \ref{sec:sim_script}).
    At this point, together with the injection rate (Eqs. \ref{eq:anna_injection} and \ref{eq:decay_injection}), and the spatial PDFs (Eqs. \ref{eq:anna_pdf} and \ref{eq:decay_pdf}), we have all the ingredients to estimate the DMiP-II component from a DM halo.

    \section{The wizard: elf-Danna-Galac}\label{sec:elfdannagalac}

    Here, we describe the CRpropa plugin elf-Danna-Galac to estimate the photon flux produced by the propagation of electrons injected from the annihilation and decay of DM particles in a DM halo, in the presence of a turbulent magnetic field.

    \subsection{Setting a DM halo}\label{sec:wizard_dmhalo}

    Using the equations described in Sec. \ref{sec:dm_modeling}, we add the class \texttt{DMHalo} to configure a spherical DM halo given the following input parameters:  sky position in J2000 coordinates, redshift $z$, total mass $M_{200}$, radius $R_{200}$, fraction of the total mass in the form of subhalos $f_\text{sub}$, minimum and maximum masses of subhalos and spectral index of the SHMF,  concentration relations of the host halo and  subhalos, width $\sigma_\text{c}$, and reduced Hubble constant $h$. Table \ref{tab:DMHalopars} shows a summary of the input parameters, their units, and the default values used in the \texttt{DMHalo} class.

    \begin{sidewaystable}[p]
        \centering
        \caption{Input parameters of the \texttt{DMHalo} class in \texttt{elf-Danna-Galac}. The type \texttt{Quantity} refers to the \texttt{astropy.units} class. For the parameters \texttt{clabel, dmprofile, csublabel} there is only one option available in the current version of the plugin.}
            \begin{tabular}{l c c c p{8cm}}
                \toprule
                Parameter & Unit & Default & Type & Short Description \\ 
                \midrule
                \texttt{name}      & --                          & --                  & \texttt{str}      & Name of the cluster \\
                \texttt{ra}        & deg                         & --                  & \texttt{Quantity} & Right Ascension (J2000) \\
                \texttt{dec}       & deg                         & --                  & \texttt{Quantity} & Declination (J2000) \\
                \texttt{z}         & --                          & --                  & \texttt{float}    & Redshift \\
                \texttt{m200}      & $M_\odot$                   & --                  & \texttt{Quantity} & Total mass of the halo \\
                \texttt{r200}      & kpc, Mpc                    & --                  & \texttt{Quantity} & Radius of the halo \\
                \texttt{dmmass}    & GeV                         & 100                 & \texttt{Quantity} & Mass of the DM particle candidate \\
                \texttt{dmsigmav}  & $\text{cm}^3~\text{s}^{-1}$ & $3.6\times10^{-26}$ & \texttt{Quantity} & Thermally average annihilation cross section \\
                \texttt{fsub}      & --                          & 0.2                 & \texttt{float}    & Fraction of the total mass in form of subhalos \\
                \texttt{msub\_min} & $M_\odot$                   & $10^8$              & \texttt{Quantity} & Minimum mass of a subhalo \\
                \texttt{msub\_max} & $M_\odot$                   & $10^{12}$           & \texttt{Quantity} & Maximum mass of a subhalo \\
                \texttt{index\_pm} & --                          & -1.9                & \texttt{float}    & Index of the SHMF \\
                \texttt{sigma\_c}  & --                          & 0.13                & \texttt{float}    & Width of the c-log-normal distribution \\
                \texttt{h}         & --                          & 0.73                & \texttt{float}    & Reduced Hubble constant \\
                \texttt{mpoints}   & --                          & 10                  & \texttt{int}      & Number of points to estimate the integral of the SHMF\\
                \texttt{clabel}    & --                          & \emph{sanchez2014}  & \texttt{str}      & Name of the c-mass relation for the host halo \\
                \texttt{dmprofile} & --                          & \emph{NFW}          & \texttt{str}      & Name of the DM profile\\
                \texttt{csublabel} & --                          & \emph{moline2017}   & \texttt{str}      & Name of the c-mass relation for the subhalos\\
                \bottomrule
            \end{tabular}
        \label{tab:DMHalopars}
    \end{sidewaystable}

    Once the input parameters are provided, \texttt{DMHalo} verifies that the value given for $R_{200}$ is consistent with the total mass of the DM halo $M_{200}$ by using the relation \cite{Navarro_1996}:

    \begin{equation}
        R_{200} = \left(\frac{3M_{200}}{4\Delta\pi\rho_\text{crit}}\right)^\frac{1}{3}\label{eq:wizard_r200},
    \end{equation}
    where $\Delta$ is the overdensity parameter \cite{bryanStatisticalPropertiesXRay1998}, set by default to 200, and the value of $\rho_\text{crit}$ is computed according to the redshift of the cluster and the cosmology $\Lambda$CDM-I. If the difference between the input and estimated values of $R_{200}$ is larger than $1\%$, \texttt{DMHalo} configures the halo using the value obtained using Eq. \ref{eq:wizard_r200}. Secondly, the class estimates the concentration $c$ of the host halo following the parametrization indicated by the \texttt{clabel} parameter. For the current release of \texttt{elf-Danna-Galac}, the parameters \texttt{clabel, dmprofile} and \texttt{csublabel} have only one option available; see Table \ref{tab:DMHalopars}.
   
    Once we have the values of $M_{200}$, $R_{200}$ and $c$, \texttt{elf-Danna-Galac} sets the scale radius $r_s$, the scale density $\rho_s$, and the saturation radius and density ($r_\text{sat},\rho_\text{sat}$) of an NFW profile to describe the DM density of the host halo (see Eq. \ref{eq:rho_nfw}). Other quantities, as the total luminosity associated with annihilation and decay of DM particles, are computed assuming the mass of the DM candidate, the thermally average cross section $\langle\sigma_\chi v\rangle$ and a lifetime $\tau_\chi$ of $10^{27}~\text{s}$.

    After setting the total DM density profile, the class \texttt{DMHalo} estimates the subhalo population of the host halo. In a first step, we estimate the normalization constant $\kappa$ by evaluating the integral \cite{strefModelingDarkMatter2017}:

    \begin{equation}\label{eq:sub_norm}
        \kappa = 4\pi\int_0^{R_{200}} {\rm d}r_\text{sub}~r_\text{sub}^2 \frac{{\rm d}n_\text{sub}}{{\rm d}V} \int_{m_\text{min}}^{m_\text{max}}{\rm d}m_\text{sub}~m_\text{sub}^{\alpha_m} \int_1^{c_\text{max}(r_\text{sub},m_\text{sub})}{\rm d}c_\text{sub}~\frac{{\rm d}n_\text{sub}}{{\rm d}c_\text{sub}};
    \end{equation}
    and $c_\text{max}(r_\text{sub},m_\text{sub})$ is estimated from \cite{strefModelingDarkMatter2017}:
    \begin{equation*}
        c_\text{max}(r_\text{sub},m_\text{sub}) = \exp{\left(\ln{\bar{c}}+8\sigma_\text{c}\right)}.
    \end{equation*}
    The integration limits for the concentration term are chosen to sample a relatively large region of the potential concentration values.

    From Eq. \ref{eq:sub_norm}, the integrals over the spatial and concentration PDFs, by definition, are 1 when evaluated over the whole volume of the host DM halo and a large range of concentration values. Then, the normalization $\kappa$ has only contribution from the integral over the SHMF, that is iteratively evaluated over \texttt{mpoints} different mass values to speed up the computation time.

    When the normalization $\kappa$ of the full subhalo PDF is estimated, we use Eq. \ref{eq:total_m_sh} and Eq. \ref{eq:fsub} to compute the total number of subhalos $N_\text{sub}$ \cite{strefModelingDarkMatter2017,Facchinetti_2022}.

    Other parameters as the luminosity distance $D_L$ and the spatial coordinates of the DM halo are derived using the cosmology $\Lambda$CDM-I and \texttt{astropy} \cite{theastropycollaborationAstropyCommunityPython2013,theastropycollaborationAstropyProjectBuilding2018,theastropycollaborationAstropyProjectSustaining2022}.

    \subsection{Populating the DM Halo with subhalos}\label{sec:wizard_subhalo}

    During the setting of a \texttt{DMHalo} object, we also populate the halo with $N_\text{sub}$ subhalos following the algorithm described in \cite{aguirre-santaellaViabilityLowmassSubhaloes2024}. We use three different samplers following the PDFs associated to the position (Eq. \ref{eq:dndV}), mass (Eq. \ref{eq:dndm}) and concentration (Eq. \ref{eq:dndc}) of the subhalos.

    As described in the previous section, we obtain the true number of subhalos $N_\text{sub}$ after evaluating Eq. \ref{eq:dndvdndmdndc}. Yet, we also introduce an uncertainty associated with statistical noise to estimate the contribution of a subhalo population on the DMiP-II component. The number of subhalos for a specific \texttt{DMHalo} instance is drawn from a Poisson distribution with mean value equal to $N_\text{sub}$. To avoid introducing more notations, we will use $N_\text{sub}$ to refer to the number of subhalos independently of the method used to compute this number.

    For the case of the spatial distribution of the subhalos, we estimate the cumulative distribution function (CDF) associated with the saturated NFW (Eq. \ref{eq:rho_nfw}) and draw from it the radial positions of the $N_\text{sub}$ subhalos. During this computation we also create an instance of the \texttt{SubHaloPopulation} container that allow the user to save the information about the subhalos into a FITS file.

    \begin{figure}[ht]
        \centering
        \includegraphics[width=0.7\linewidth]{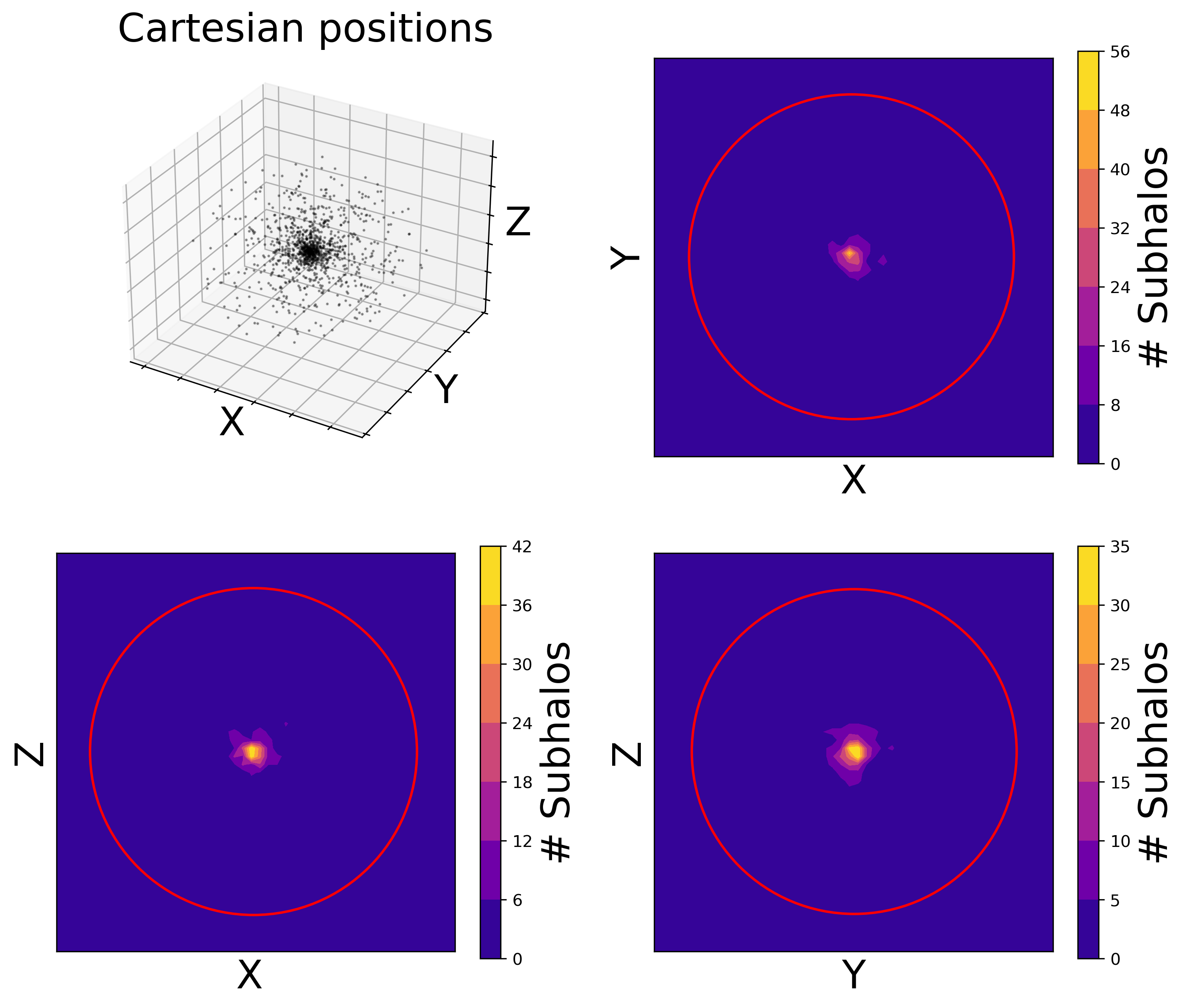}
        \caption{Spatial distribution of subhalos for a DM halo with a mass of $M_{200} = 1.8\times10^{14}M_\odot$ and $R_{200}\thicksim1.4~\text{Mpc}$. The top left panel shows the distribution in the coordinate system with origin in the center of the halo. The other three panels show the projections along the planes X--Y (top right panel), X--Z (bottom left), and Y--Z (bottom right). The color bar shows the number of subhalos with masses in the range from $10^8M_\odot$ to $0.01M_{200}$. The red circle has a radius $r=0.75 R_{200}$.}
        \label{fig:subhalo_example}
    \end{figure}

    Figure \ref{fig:subhalo_example} shows an example of this calculation for a DM halo with $M_{200}=1.8\times10^{14}M_\odot$. In the same figure, we also show the numerical density of the subhalos along different planes. We observe that this density exhibits a peak at the center of the DM halo and quickly drops towards its outskirts, qualitatively matching the description of the NFW profile that was used to generate the PDF for the spatial distribution of the substructure in the first place.

    \subsection{Magnetic field grids}\label{sec:bfield_grid}

    As explained in Section \ref{sec:icm_propagation}, the magnetic field is modeled by a turbulent component with a radial decay given by a $\beta$ model. In \texttt{elf-Danna-Galac}, the creation of this magnetic field is done in two steps. By employing the class \texttt{\seqsplit{CRpropa.SimpleGridTurbulence}}, we initialize a turbulent magnetic field using a 3D Cartesian grid aligned with the cluster's center. For the radial modulation, we first compute the values of the $\beta$ model over a \texttt{numpy} Cartesian grid and use the \texttt{\seqsplit{CRpropa.ModulatedMagneticFieldGrid}} class to scale the turbulent magnetic field. We use a block-wise evaluation approach \cite{golubMatrixComputations2012} to speed up the calculations on the \texttt{numpy} grid \footnote{For example, for a 3D grid with $511^3$ cells, the evaluation of the $\beta$ model takes less than 40 seconds using block-wise processing with a chunk size of 32 in an Apple M3 Pro chip.}.

    \begin{figure}[ht]
        \centering
        \includegraphics[width=0.8\linewidth]{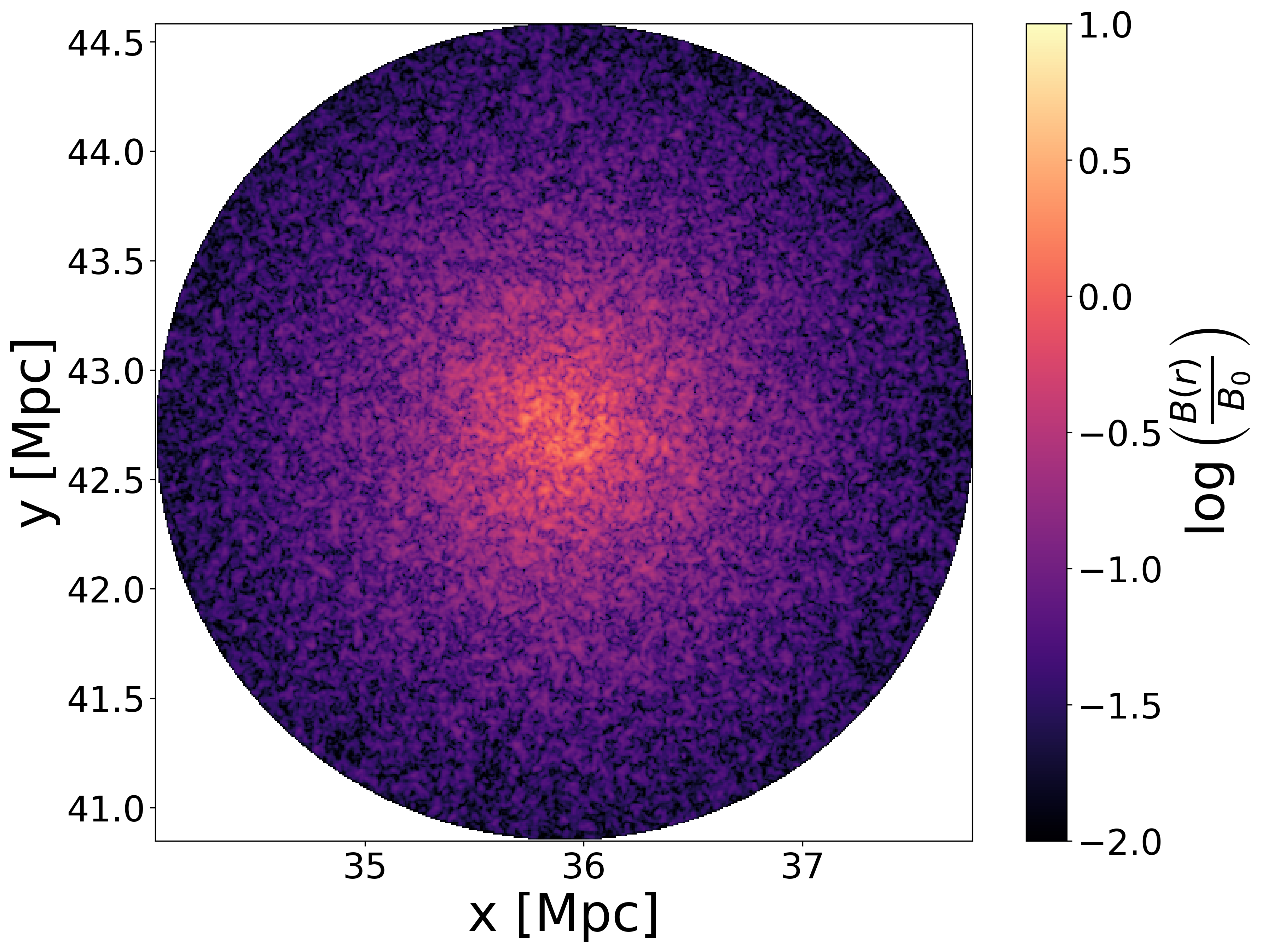}
        \caption{Turbulent magnetic field of a Perseus-like cluster projected on the $x-y$ plane. For more details about the central value and correlation lengths, see Section \ref{sec:perseus}.}
        \label{fig:perseus_bfield}
    \end{figure}

    Figure \ref{fig:perseus_bfield} shows the resulting turbulent magnetic field projected on the $x-y$ plane for a Perseus-like cluster. More details of the parameters used to model this magnetic field structure are presented later in Section \ref{sec:perseus}.

    \subsection{DM Probability Density Functions}\label{sec:dmpdfs}

    We need to indicate \texttt{CRpropa} what is the probability that a position $\vec{r}$ within the DM halo is a DM-induced particle injection point. We introduce the methods \texttt{\seqsplit{SmoothDMHaloMassDensityGrid}} and \texttt{\seqsplit{SmoothDMHaloMassSquaredDensityGrid}} to evaluate the injection probabilities for annihilation (Eq. \ref{eq:anna_injection}) and decay (Eq. \ref{eq:decay_injection}). Under the hood, both functions evaluate the quantities $\rho(r)^2$ and $\rho(r)$ respectively over a \texttt{numpy} grid defined relative to the DM halo's center, then use the \texttt{\seqsplit{CRpropa.DensityGrid}} to create a custom density grid to be used in the definition of a \texttt{\seqsplit{CRpropa.Source}}.

    \begin{figure}[ht]
        \centering
        \includegraphics[width=0.48\linewidth]{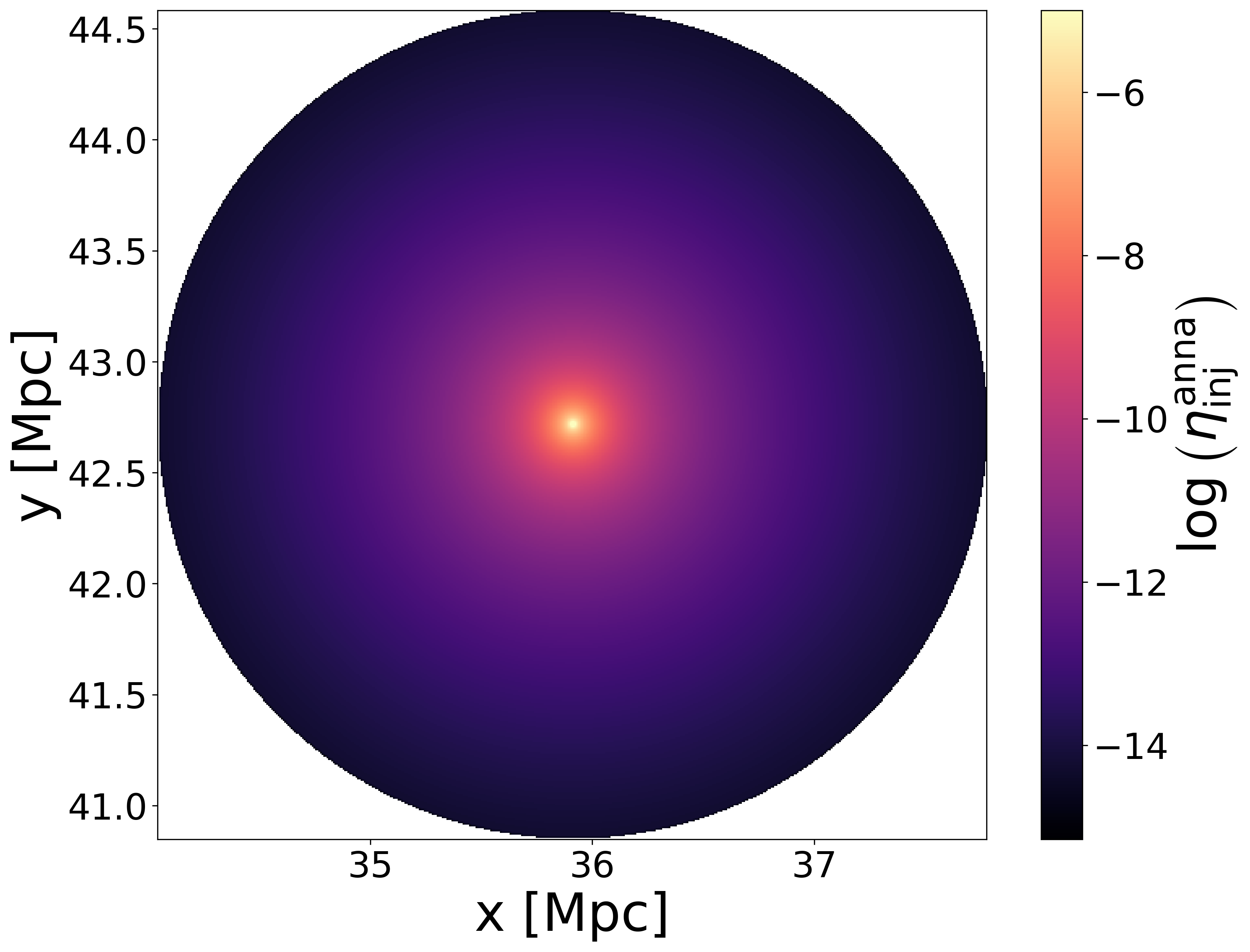}
        \includegraphics[width=0.48\linewidth]{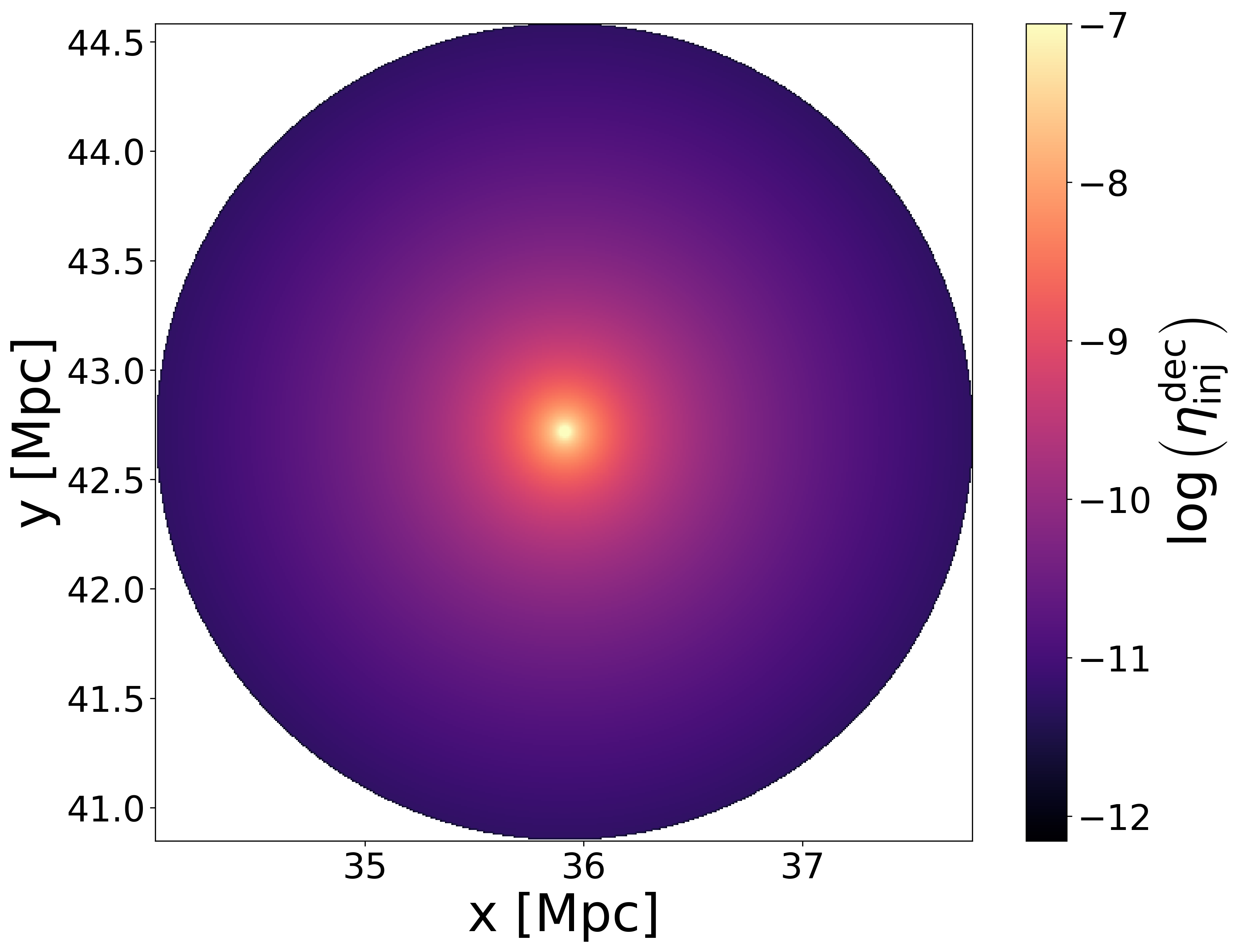}
        \caption{Spatial injection probability of electrons following the annihilation (left panel) and decay (right panel) of WIMPs in a Perseus-like cluster with $M_{200}=8.15\times10^{14}M_\odot$. For both panels, the 3D Cartesian grid has a step of $r_\text{cell}\thicksim7.3~\text{kpc}$. We used a value of $r_\text{inner}$ equal to $r_\text{cell}$ and $\rho_\text{inner}=\rho(r_\text{cell})$.}
        \label{fig:injection_rates}
    \end{figure}

    The methods used to estimate the injection rates evaluate the functions over the 3D Cartesian grids and make use of a block-wise calculation to reduce the computation time.

    As mentioned before, in most cases the saturation radius $r_\text{sat}$ derived from the $\rho_\text{sat}$ is too small compared to the spatial resolution of the majority of current N-body simulation codes. To avoid potential interpolation errors due to the difference in size between the grid step used by \texttt{\seqsplit{CRpropa.DensityGrid}} and the actual value of $r_\text{sat}$, we ask for the values of an artificial saturation radius $r_\text{inner}$ and density $\rho_\text{inner}$. The introduction of these parameters partially mitigates the problem of large difference between the peak density reached at the center and the rest of the volume of the DM halo (approximately nine orders of magnitude), that would translate into extremely long computation times to have a  sufficiently large number of injected particles in the DM halo outskirts via the simulations. However, this could artificially introduce a core large enough to underestimate the injection rate at the center of the cluster. For reference, for a DM halo with $M_{200}=1.8\times10^{14}~M_\odot$, the impact of changing the saturation radius from $r_\text{sat}\thicksim10^{-4}~\text{pc}$ to $r_\text{inner}\thicksim7.3~\text{kpc}$ modifies the total annihilation and decay rates by less than $10\%$.

    Figure \ref{fig:injection_rates} shows the electron injection probability for annihilation (left panel) and decay (right panel) in a Perseus-like galaxy cluster. For both panels, the 3D Cartesian grid has a step of $r_\text{cell}\thicksim7.3~\text{kpc}$. We used a value of $r_\text{inner}$ equal to $r_\text{cell}$ and $\rho_\text{inner}=\rho(r_\text{cell})$.

    \subsection{Running a simulation}\label{sec:sim_script}

    The previous calculations are coded in a small script to configure the different \texttt{CRpropa} modules, run a simulation, and save the data.

    In a first processing step, we create a \texttt{DMHalo} object following Sections \ref{sec:wizard_dmhalo} and \ref{sec:wizard_subhalo}. This also includes the computation of the \texttt{\seqsplit{CRpropa.DensityGrid}} instance used for the definition of a \texttt{CRpropa.Source}. The \texttt{\seqsplit{CRpropa.DensityGrid}} is configured only for the annihilation or decay according to the user's input. In a subsequent step, we set up the turbulent magnetic field grid used for the diffusion, see Section \ref{sec:bfield_grid}.

    Secondly, we set the \texttt{CRpropa} diffusion and interaction modules. We activate the \texttt{CRpropa.DiffusionSDE} that uses the turbulent magnetic field, computed previously, as an input. We also indicate the particles that will be injected into the system and their energy spectrum. For this project, we only consider electrons (CRe) that are injected following a power law  energy distribution with spectral index of -2 (${\rm d}N_e\propto E_e^{-2}{\rm d}E_e$). As mentioned before, we are only considering the IC scattering of CRe off CMB photons so we activate the modules \texttt{\seqsplit{CRpropa.CMB}} and \texttt{\seqsplit{EMInverseComptonScattering}} with a moderate thinning\footnote{Because the tracking of all photons produced during the IC scattering is beyond computational limit, only a fraction of them are considered and an extra weight is included to estimate the true number of photons produced during a run. This approach is called \emph{thinning} in \texttt{CRpropa}.} to avoid longer computation times.

    We then place an observer on an imaginary sphere centered in the DM halo with a veto over all particles except for photons. We activate all the available columns by using \texttt{\seqsplit{Output.Everything}} and save the numerical values pertaining to the propagation of the DMiC-I component into a \texttt{pyarrow.parquet} file for major compression level, fast read and operations over data columns.

    \begin{table}[p]
        \centering
        \caption{Options for the \texttt{cli}-app \texttt{diffedm}.}
        \adjustbox{max width=\textwidth,max totalheight=\textheight}{%
            \begin{tabular}{l c p{7cm}}
            \toprule
            Option                 & Default            & Description \\
            \midrule
            \verb|--srcname|       & Virgo              & Name of the cluster\\
            \verb|--srcz|          & 0.0043             & Redshift of the cluster\\
            \verb|--dmprofile|     & nfw                & Label for DM profile parametrization\\
            \verb|--dmsource_type| & extended\_smooth   & Point or Extended like DM injection sources\\
            \verb|--m200|          & $3.5\times10^{14}$ &  Mass enclosed up to a radius where $\rho(<r)=200\times\rho_\text{crit}$ [Msun] \\
            \verb|--r200|          & 1406               & Radius where $\rho(<r)=200\times\rho_\text{crit}$ [kpc]\\
            \verb|--ra|            & 12                 & Right Ascension [deg]\\
            \verb|--dec|           & 27                 & Declination [deg]\\
            \verb|--process|       & anna               & Annihilation [anna] or Decay [decay]\\
            \verb|--emin|          & 100                & Minimum energy of electrons [GeV]\\
            \verb|--emax|          & $10^5$             & Maximum energy of electrons [GeV]\\
            \verb|--nparticles|    & 1000               & Number of particles to be simulated\\
            \verb|--brms|          & 5                  & RMS value of the turbulence field [muG]\\
            \verb|--lmin|          & 0.02               & Minimum scale of the turbulence field [kpc]\\
            \verb|--lmax|          & 0.15               & Maximum scale of the turbulence field [kpc]\\
            \verb|--eta_index|     & 0.33               & Index of the B field dependence with radial distance\\
            \verb|--core_radius|   & 0.25               & Size of the electron density core radius [kpc]\\
            \verb|--diff_epsilon|  & 0.1                & Anisotropy factor of the diffusion coefficient\\
            \verb|--diff_scale|    & 0.1                & Scaling factor to set the diffusion coefficient\\
            \verb|--diff_alpha|    & 0.1                & Spectral index for the Diff coeff = $E^{-\alpha}$\\
            \verb|--ncells|        & 511                & Odd number of points in the spatial grid\\
            \verb|--maxtries|      & 100000             & Maximum number of tries for source sampling\\
            \verb|--chunksize|     & 32                 & Size of chunks to compute grids\\
            \verb|--ofname|        & OFNAME             & Output file name [parquet]\\
            \verb|--odir|          & ./                 & Output directory to save files\\
            \bottomrule
            \end{tabular}
            \label{tab:diffedm_options}
        }
    \end{table}

    The script used for simulation is available as a \texttt{cli-app} after the installation of \texttt{elf-Danna-Galac}, under the name \texttt{diffedm}. Table \ref{tab:diffedm_options} shows a complete list of the options available to configure the script and run a simulation. The diagram in Figure \ref{fig:simsetup} shows the configuration setup used to run a simulation. For reference, running a simulation that injects $2\times10^{5}$ particles, uses 70 cores for processing the \texttt{CRpropa simulation} and around 5 extra cores to save the data into a \texttt{parquet} file. It takes approximately 40 minutes to complete the simulation. Because most of the optimizations in \texttt{elf-Danna-Galac} come from the computations of grids associated with the turbulent magnetic field and the DM density, as well as the configuration of a DM halo, $90\%$ of the computation time is consumed by the \texttt{CRpropa} simulation.

    \subsection{Recovering luminosity and flux}\label{sec:DMweightning}

    The simulation run by \texttt{elf-Danna-Galac} follows the propagation of CRe injected following a power law energy distribution, and the spectral index of this injection is inherited by the photons produced during the IC scattering. We convert the output of the \texttt{CRpropa} simulation to describe the theoretical SED of CRe described by the annihilation or decay of WIMPs through the weight function given by \cite{armengaudUltrahighEnergyNuclei2005,mertenModelingCosmicRayTransport2024,rossoniAnisotropySignalUltrahighenergy2025}:

    \begin{equation}\label{eq:weights}
        W_\text{CRpropa}^\text{DM}(E_\gamma;E_e) = \frac{Q_i^\text{ann,decay}}{n_\text{sim}}\times\frac{\text{PDF}_\text{DM}}{\text{PDF}_\text{sim}},
    \end{equation}
    where $Q_i^\text{ann,decay}$ is the total injection rate for annihilation or decay of WIMPs via the channel $i$ (see Eqs. \ref{eq:anna_injection} and \ref{eq:decay_injection}); $n_\text{sim}$ is the total number of electrons injected in the simulation. $\text{PDF}_\text{DM}$ is the probability that a CRe has energy $E_e$, given the DM-induced spectrum computed from \texttt{cosmiXs}. Similarly, $\text{PDF}_\text{sim}$ is the probability that a CRe has energy $E_e$, given the spectrum used to inject particles in the simulations. In general, the spectral PDFs are:

    \begin{equation}
        \text{PDF}_\text{spec} = \left.\frac{{\rm d}N_e}{{\rm d}E_e}\right|_{E_e}\times\left(\int_{E_\text{min}}^{E_\text{max}}{\rm d}E~\frac{{\rm d}N_e}{{\rm d}E_e}\right)^{-1}.\label{eq:spectral_pdf}
    \end{equation}

    The estimation of $Q_i^\text{ann,decay}$ and $\text{PDF}_\text{DM}$ requires the evaluation of the spectrum of electrons resulting from the annihilation or decay of WIMPs for the specific channel $i$. In \texttt{elf-Danna-Galac}, we added the class \texttt{dmspectrum} to estimate the number of particles injected given the mass of the DM candidate, the energy range and the annihilation or decay channel. Table \ref{tab:dmspectrumclass} shows a complete list of the parameters to initialize the class. The spectrum of particles obtained from annihilation or decay of WIMPs is estimated for any WIMP mass and for any energy of the particle of interest through an interpolator obtained from the data available from both \texttt{cosmiXs} \cite{arina2023cosmixscosmicmessengerspectra} and \texttt{PPPC4DMID}\footnote{We keep the option to estimate the spectrum from the legacy project PPPC4DMID for comparison purposes.} \cite{marcocirelliPPPC4DM2011}. Both the interpolator and the spectrum for a given energy range are accessible through the \texttt{\seqsplit{dmspectrum.interpolator}} and \texttt{\seqsplit{dmspectrum.spectrum}} methods.

    \begin{table}[ht]
        \centering
        \caption{Parameters of the \texttt{dmspectrum} class in \texttt{elf-Danna-Galac}.}
        \begin{tabular}{l c c p{7cm}}
            \toprule
            Parameter         & Unit & Default            & Description \\
            \midrule
            \texttt{dm\_mass} & GeV  & --                 & Mass of dark matter particle \\
            \texttt{emin}     & GeV  & --                 & Minimum energy to compute spectra \\
            \texttt{emax}     & GeV  & --                 & Maximum energy to compute spectra \\
            \texttt{channel}  & --   & --                 & Annihilation/Decay channel \\
            \texttt{process}  & --   & \texttt{anna}      & Annihilation (anna) or Decay (decay) \\
            \texttt{project}  & --   & \texttt{cosmiXs}   & Origin of the data used to compute the DM spectrum \\
            \texttt{epoints}  & --   & 100                & Number of points in energy spectrum \\
            \texttt{particle} & --   & \texttt{positrons} & Type of particle to compute spectrum for Options: 'positrons', 'gamma', 'antiprotons' \\
            \bottomrule
        \end{tabular}
        \label{tab:dmspectrumclass}
    \end{table}

    We included the option \texttt{particle} to indicate which spectrum will be computed. This is useful considering that other charged particles (as protons) could be produced as a result of DM annihilation or decay. However, the impact of the propagation of DMiP-I (prompt photons) and other charged particles is left for future works.

    A second spectral weight results from the thinning applied by \texttt{CRpropa}, $W_\text{thin}$. The total spectral weight to convert from \texttt{\seqsplit{CRpropa}} photon counts to photon rate is:

    \begin{equation}
        W(E_\gamma;E_e) = W_\text{CRpropa}^\text{DM} \times W_\text{thin}
    \end{equation}

    Once we obtain the photon rate we can estimate other quantities such as the DM luminosity and the SED. 

    \begin{figure}[p]
        \centering
        \includegraphics[width=\linewidth]{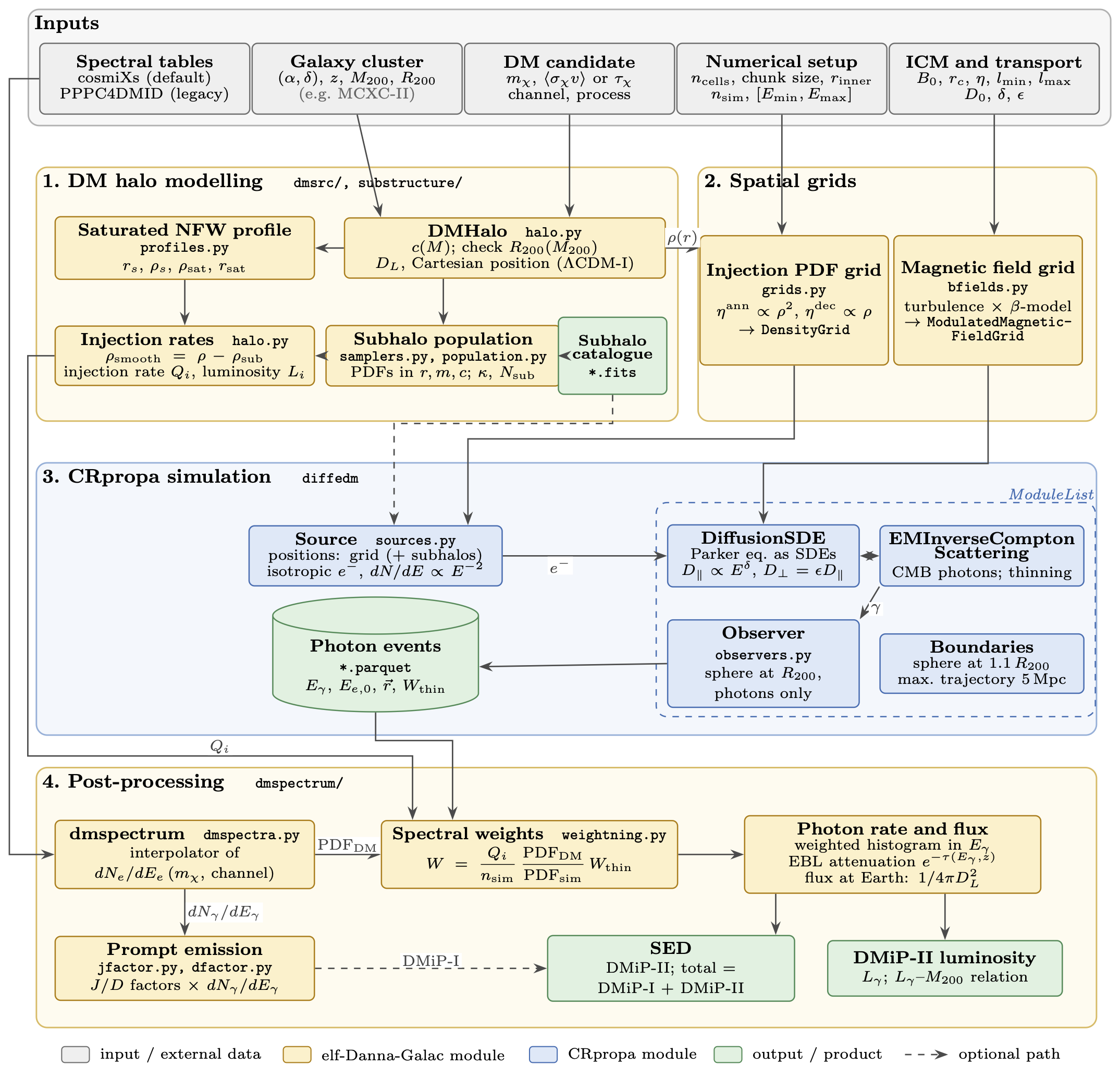}
        \caption{Structure and workflow of elf-Danna-Galac. Grey boxes are user inputs and external data, amber boxes are elf-Danna-Galac modules (source files in typewriter font), blue boxes are CRpropa modules, and green boxes are outputs. Dashed arrows indicate optional paths.}
        \label{fig:flowchart}
    \end{figure}

    Figure~\ref{fig:flowchart} summarizes the structure of elf-Danna-Galac and the full chain of calculations required to obtain the DMiP-II component. Starting from the properties of the galaxy cluster, the DM candidate, the ICM, and the numerical setup, the plugin configures the DM halo and its subhalo population, and evaluates the spatial grids for the injection probability and the turbulent magnetic field. These grids are passed to CRpropa, which propagates the injected electrons through the ICM and records the secondary photons produced by IC scattering off the CMB. Finally, the photon events are re-weighted to the DM-induced electron spectrum and corrected for EBL attenuation to derive the SED and luminosity of the DMiP-II component, which can be combined with the prompt DMiP-I emission to obtain the total DM-induced flux.

    In the next sections, we provide two examples where we estimate the expected SED (Section \ref{sec:perseus}) and luminosity (Section \ref{sec:DMrelation}) of the DMiP-II component in nearby clusters.
    
    \section{DM-induced gamma-ray flux in a Perseus-like galaxy cluster}\label{sec:perseus}

    We consider the Perseus cluster of galaxies to show the contribution of the DMiP-II component to the SED and the importance of considering propagation effects within the ICM. The Perseus cluster (Perseus hereafter) is one of the most luminous sources in the X-ray sky \cite{vanweerenLOFARHighbandAntenna2024}, and one of the best targets to search for DM decay \cite{Abe_2024,urbanSuzakuSearchDark2015,acciariConstrainingDarkMatter2018}. Perseus is located at redshift $z_\text{Perseus}=0.018$ ($D_L=74.52~\text{Mpc}$) and equatorial coordinates $(49.95,41.51)~\text{deg}~[\text{J2000}]$ \cite{mcxcii}. According to the Meta Catalog of X-ray Clusters (MCXC-II) \cite{mcxcii}, Perseus has a mass of $M_{500}=6.04\times10^{14}~M_\odot$, and radius $R_{500} = 1277.8~\text{kpc}$. Since we use the $\Delta=200$ for the input parameters to describe the DM halo in \texttt{\seqsplit{elf-Danna-Galac}}, we need to convert the MCXC-II $[M_{500},R_{500}]$ values to $[M_{200},R_{200}]$. The conversion between over-densities requires to assume a DM density profile and a concentration to derive the scale radius $r_s$ from $[M_{500},R_{500}]$. This calculation depends on the redshift of the cluster as the critical density of the Universe evolves with the redshift, too. However, for the redshifts and cluster masses considered here, the ratio of $M_{200}$ and $M_{500}$ is constant:

    \begin{equation}\label{eq:m500_to_m200}
        M_{200} \approx 1.35~M_{500},
    \end{equation}
    that is consistent with observations and theoretical estimations, see for example \cite{huSampleVarianceConsiderations2003,piffarettiMCXCMetacatalogueXray2011,liangGrowthEnrichmentIntragroup2016,rinesHeCSSZHECTOSPECSURVEY2016,parroniNextGenerationVirgo2017,Benedikt}. 
    Using Eq. \ref{eq:m500_to_m200}, we obtain  $M_{200}=8.15\times10^{14}~M_\odot$ and $R_{200}=1863.7~\text{kpc}$ for Perseus.

    We assume that the magnetic field of Perseus is described by a $\beta$ model (see Eq. \ref{eq:magnetic_field}) with a core radius $r_c = 278~\text{kpc}$ \cite{Abe_2024,churazovXMMNewtonObservationsPerseus2003}, index $\eta=0.6$ \cite{ehlertConnectingTurbulentVelocities2021} and normalization $B_0=5~\mu\text{G}$ \cite{ahnenDeepObservationNGC2016,aleksicConstrainingCosmicRays2012}. We note that other works use a double beta model and a stronger central magnetic field of $B_0\thicksim20~\mu\text{G}$ to describe the magnetic field of Perseus and its relaxed core \cite{Abe_2024,taylorMagneticFieldsCentre2006}. Our selection of a flat spatial profile could introduce an underestimation of DMiP-II, specially in the center of the cluster. However, this model is enough to show the viability of our hypothesis and the contribution to the total DM-induced SED. Table \ref{tab:perseus_pars} summarizes all the parameters used to describe Perseus in our simulation. Figure \ref{fig:perseus_bfield} shows the turbulent magnetic field along the $x-y$ plane. The grid used for the calculation has $n_\text{cells} = 511^3$ cells with a step size of $2\times R_{200}/511 \approx 7.29~\text{kpc}$ aligned with the center of Perseus.

    \begin{table}[ht!]
        \caption{Parameters to describe the different properties of the Perseus cluster in our simulation, see Section \ref{sec:perseus} for more details.}
        \centering
        \begin{tabular}{l c c}
            \toprule
            Parameter    & Value & Unit \\
            \midrule
            Redshift       & 0.018               & -- \\ 
            Distance       & 74.52               & Mpc \\
            RA (J2000)      & 49.95               & deg \\
            DEC (J2000)     & 41.51               & deg \\
            $M_{500}$      & $6.04\times10^{14}$ & $M_\odot$\\
            $M_{200}$      & $8.15\times10^{14}$ & $M_\odot$\\
            $R_{500}$        & 1277.8              & kpc \\
            $R_{200}$        & 1863.7              & kpc \\
            $B_0$          & 5.0                 & $\mu\text{G}$ \\
            $r_\text{c}$   & 278.0               & kpc \\
            $\eta$         & 0.6                 & -- \\
            Cell width     & 7.29                & kpc \\
            $n_\text{sim}$ & $10^6$              & -- \\
            $N_\text{sub}$ & 2200                & -- \\
            \bottomrule
        \end{tabular}
        \label{tab:perseus_pars}
    \end{table}


    Using the same geometry for the grid as for the magnetic field, we compute the injection probability for annihilation and decay (Eqs. \ref{eq:anna_injection} and \ref{eq:decay_injection}) in the DM halo of Perseus. Figure \ref{fig:injection_rates} shows the injection probabilities on the $x-y$ plane. As expected, the central region dominates the injection probability. For the case of annihilation, left panel of Figure \ref{fig:injection_rates}, the injection probability $\eta_\text{inj}^\text{ann}$ is computed only for the extended, smooth term of the DM density. We also consider the contribution of the subhalos in Perseus using a list of point sources with coordinates obtained from the population method described in Section \ref{sec:sh_population}. We estimated a total of $N_\text{sub}\approx2200$ subhalos in Perseus.

    Using \texttt{\seqsplit{elf-Danna-Galac.diffedm}} script, we run a \texttt{CRpropa} simulation injecting $10^6$ electrons and record the photons reaching an observer placed on a sphere centered in Perseus with radius $r_\text{obs}=R_{200}$. Then, we compute the expected DMiP-II luminosity for the annihilation (decay) of WIMPs to $\tau$ leptons, $W$ bosons, electrons and $b$ quarks. We consider a DM candidate with a mass of 100 TeV and the attenuation of gamma rays due to the EBL radiation field using the model by Saldaña-López et al. \cite{2021_EBL_Saldana}.

    \begin{figure}[ht!]
        \centering
        \includegraphics[width=\linewidth]{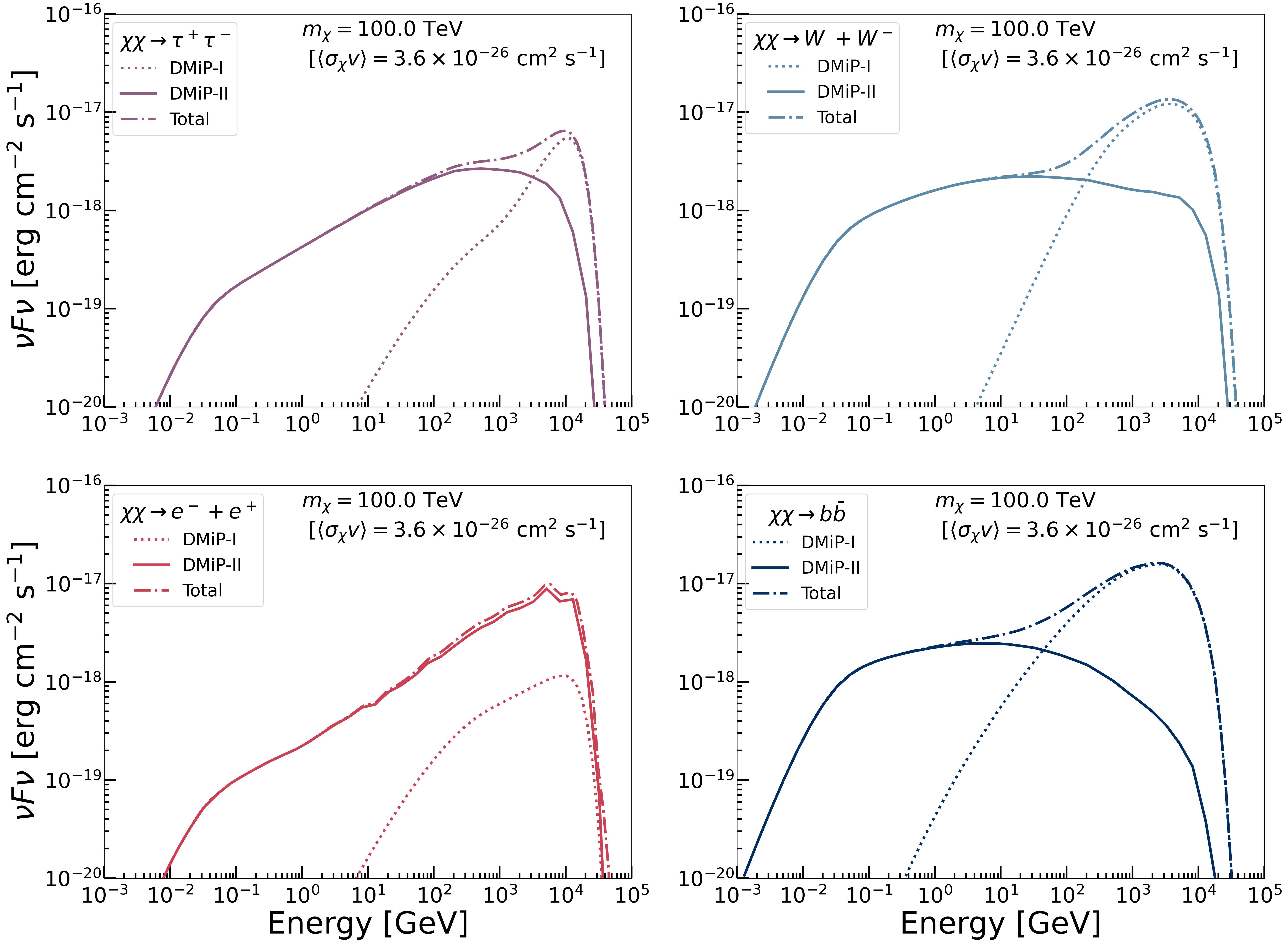}
        \caption{SED from the annihilation of $100~\text{TeV}$ WIMPs in Perseus. We consider different annihilation channels: to $\tau$ leptons (upper-left panel), $W$ bosons (upper-right panel), $e$ (lower-left panel), and $b$ quarks (lower-right panel). Solid lines correspond to the emission induced by the propagation of DMiC-I electrons in the ICM of Perseus. Dotted lines refer to the contribution of the DMiP-I component (prompt emission). The dash-dotted line is the total emission.}
        \label{fig:perseus_sed_anna}
    \end{figure}

\begin{figure}[ht!]
        \centering
        \includegraphics[width=\linewidth]{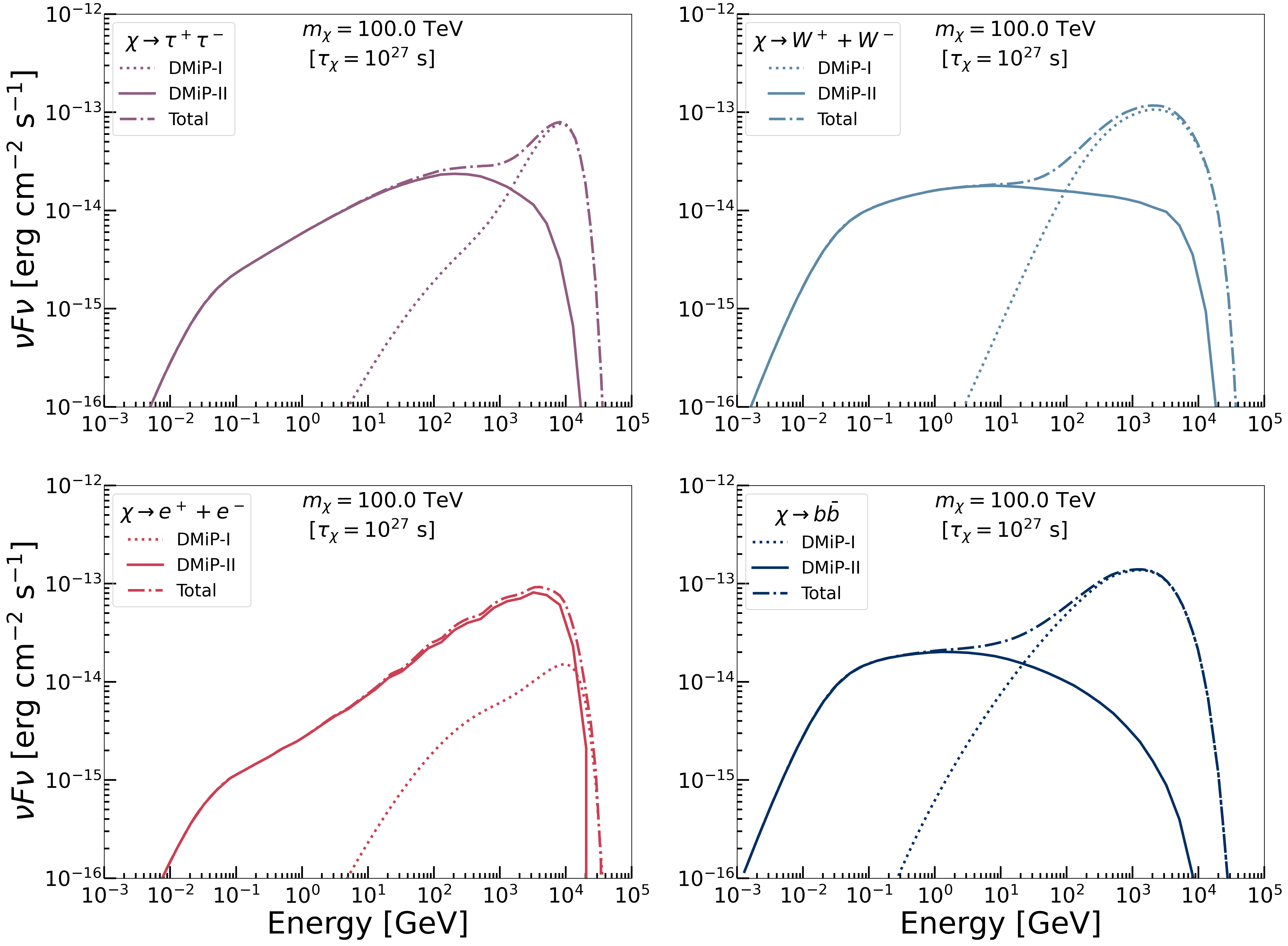}
        \caption{SED from the decay of $100~\text{TeV}$ WIMPs in Perseus. We consider different decay channels: to $\tau$ leptons (upper-left panel), $W$ bosons (upper-right panel), $e$ (lower-left panel), and $b$ quarks (lower-right panel). Solid lines correspond to the emission induced by the propagation of DMiC-I electrons in the ICM of Perseus. Dotted lines refer to the contribution of the DMiP-I component (prompt emission). The dash-dotted line is the total emission.}
        \label{fig:perseus_sed_decay}
    \end{figure}

    Figures \ref{fig:perseus_sed_anna} and \ref{fig:perseus_sed_decay} show the total DM-induced SED obtained from the annihilation and decay of WIMPs in Perseus. In all cases, the solid lines represent the DMiP-II component that results from the propagation of electrons obtained from the annihilation and decay of WIMPs (DMiC-I) injected into the ICM of Perseus. Dotted lines correspond to the prompt emission (DMiP-I) contribution normally used in indirect DM searches. Note that, for the annihilation/decay channels to $\tau$, $W$ and $b$, the DMiP-II component dominates the lowest considered energy regime of gamma-rays ($E_\gamma\leq1.0~\text{TeV}$) in a region where traditionally no emission is expected. This energy range coincides with the operational energy window of the Fermi-LAT satellite \cite{Ajello_2021}, highlighting the importance of this component to extend and improve the constraining power of Fermi-LAT to ultra-heavy DM candidates. Also, contrary to standard expectations where no DMiP-II component is considered, is that the annihilation/decay to $b$ quarks exhibits an important tail towards low energies that results from the hadronization and posterior decay of charged pions.
    
    For the annihilation/decay to $e$ (lower-left panel in Figures \ref{fig:perseus_sed_anna} and \ref{fig:perseus_sed_decay}), the total SED is dominated (at the peak of the emission, $E_\gamma\thicksim10~\text{TeV}$, $\nu F_\nu\thicksim10^{-17}$ and $\thicksim10^{-13}~\text{erg}~\text{cm}^{-2}~\text{s}^{-1}$ for annihilation and decay respectively) by the DMiP-II photons in the whole energy range from MeV to tens of TeV, while the DMiP-I gamma rays are about one order of magnitude lower. Different to the other annihilation/decay channels, the gamma-ray emission induced from the propagation of DMiC-I indicates that gamma-ray observatories such as LHAASO \cite{aharonianObservationCrabNebula2021,aharonianPerformanceLHAASOWCDAObservation2021} or future facilities like CTAO \cite{schiavone_2026} and SWGO \cite{GOKSU2026171304} should be able to constrain DM parameters from deep observation of nearby galaxy clusters. 
    
    As we indicated in Section \ref{sec:intro}, our hypothesis and code are easily scalable to other astrophysical systems such as the Milky Way and dwarf satellite galaxies.

    \section{DM Halo Mass -- DM Luminosity relation}\label{sec:DMrelation}

    To study the luminosity of the DMiP-II component, we use a subsample of nearby galaxy clusters taken from MCXC-II \citep{mcxcii}. The MCXC database compiles the information of all X-ray observations of galaxy clusters, containing physical quantities such as the luminosity and mass up to radius $R_{500}$, $L_{500}$ and $M_{500}$. The MCXC-II contains around 2200 galaxy clusters. For this study, we reduce the sample using the following criteria optimized for the Fermi-LAT satellite:

    \begin{enumerate}
    
        \item The cluster has a reported redshift smaller than 0.1.
        \item The cluster has a mass larger than $M_{500} > 10^{14}~M_\odot$.
        \item The cluster is far from the Galactic plane, $|b_\text{gc}| > 20~\text{deg}$.
    
    \end{enumerate}

\begin{figure}[hbtp]
        \centering
        \includegraphics[width=1\linewidth]{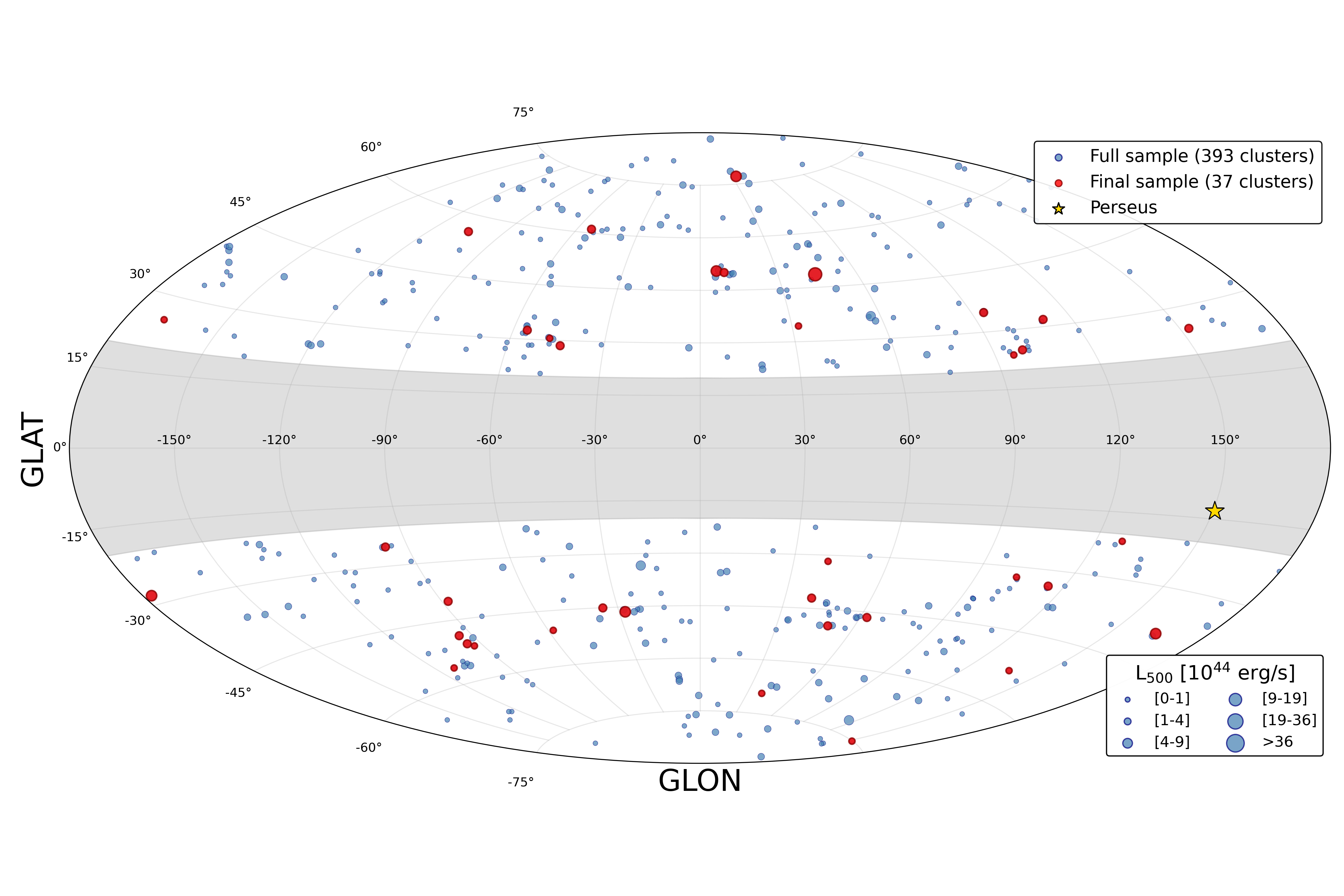}
        \caption{Distribution of MCXC-II galaxy clusters remaining after the adoption of the selection criteria described in Section \ref{sec:DMrelation} and optimized for the Fermi-LAT satellite. Red circles refer to our reduced, final sample representative of the MCXC-II galaxy clusters to estimate the relation between the DM-halo mass and luminosity of the DMiP-II component. The yellow star represents the Perseus cluster, which is also considered to estimate the observed SED of the total DM-induced gamma-ray flux.}
        \label{fig:skymap}
    \end{figure}

    The resulting selection includes 392 clusters. From them, we draw a representative sample by binning the mass of the clusters in 5 logarithmic bins and selecting 8 clusters in each bin whenever possible. Our final sample consists of 37 galaxy clusters with masses in the range from $10^{14}~M_\odot$ to $10^{15}~M_\odot$. See Figure \ref{fig:skymap}.

    As in the case of Perseus, Section \ref{sec:perseus}, we computed the masses and radii of the clusters by scaling from the reported MCXC-II values from $\Delta=500$ to $\Delta=200$, Eq. \ref{eq:m500_to_m200}.  We then use the values of Perseus to estimate $B_0$ and $r_c$ for all the clusters assuming universality at first order, i.e. that the ratios $B_0/M_{500}$ \cite{dolagEvolutionStructureMagnetic2002,balboniCHEXMATEScalingRelations2025} and $r_c/M_{500}$ are similar for all the clusters. While the actual scaling relations of $B_0$ and $r_c$ with the mass of the clusters could be more complex \cite{berlokPICOClusterProjectPresenting2026,cassanoConstrainingGalaxyClusters2006}, we here adopt this simple approach to estimate the contribution of DMiP-II to the total flux. We note that this may underestimate the total DM-induced flux used to build the scaling relation. A more detailed study on the magnetic field strength is out of the scope of the present work and is left to a future study. Table \ref{tab:mcxc_sample} provides cluster names and main physical parameters of the final representative sample.

    \begin{table}[p]
        \centering
        \caption{Representative MCXC-II cluster sample used to study the DM luminosity of the DMiP-II component. The columns are the MCXC-II name of the cluster, the original catalog where the cluster is reported, its redshift, virial mass and radius, $M_{200}$ and $R_{200}$, luminosity distance $D_L$, and the core radius $r_\text{c}$ and central value $B_0$ to model the magnetic field according to Eq. \ref{eq:magnetic_field}.}
        \label{tab:mcxc_sample}
        \adjustbox{max width=0.98\textwidth,max height=0.98\textheight}{%
            \begin{tabular}{l c c S[table-format=1.3] S[table-format=4.1] S[table-format=3.1] S[table-format=3.1] S[table-format=1.1]}
            \toprule
            \textbf{Name} & \textbf{Catalog} & \textbf{Redshift} & \textbf{$M_{200}$} & \textbf{$R_{200}$} & \textbf{$D_L$} & \textbf{$r_c$} & \textbf{$B_0$} \\
             {}  & {} & {} & {($10^{14} M_\odot$)} & {(kpc)} & {(Mpc)} & {(kpc)} & {($\mu$G)} \\
            \midrule
            RXC J1558.3+2713 & NORAS    & 0.0894 & 10.81 & 2001.7 & 391.8 & 368.8 & 6.6 \\
            A 2029           & BCS      & 0.0766 & 9.61  & 1933.0 & 332.7 & 328.0 & 5.9 \\
            RXC J0413.4+1028 & NORAS    & 0.0882 & 8.57  & 1853.0 & 386.2 & 292.2 & 5.3 \\
            RXC J0258.9+1334 & NORAS    & 0.0739 & 7.76  & 1801.5 & 320.4 & 264.9 & 4.8 \\
            RXC J1348.8+2635 & NORAS    & 0.0622 & 7.30  & 1771.4 & 267.5 & 249.0 & 4.5 \\
            RXC J2201.9-5956 & REFLEX   & 0.0980 & 6.15  & 1653.7 & 432.0 & 209.8 & 3.8 \\
            RXC J0431.4-6126 & REFLEX   & 0.0589 & 6.05  & 1666.1 & 252.7 & 206.5 & 3.7 \\
            RXC J1347.4-3250 & REFLEX   & 0.0391 & 6.01  & 1673.0 & 165.4 & 205.2 & 3.7 \\
            RXC J1703.8+7838 & NORAS    & 0.0581 & 5.65  & 1628.8 & 249.1 & 192.8 & 3.5 \\
            RXC J1258.6-0145 & REFLEX   & 0.0845 & 5.50  & 1600.1 & 369.1 & 187.5 & 3.4 \\
            RXC J1712.7+6403 & NORAS    & 0.0809 & 5.00  & 1552.8 & 352.5 & 170.7 & 3.1 \\
            RXC J0342.8-5338 & REFLEX   & 0.0590 & 4.87  & 1550.0 & 253.1 & 166.3 & 3.0 \\
            RXC J2214.5-1022 & REFLEX   & 0.0980 & 4.79  & 1522.1 & 432.0 & 163.5 & 2.9 \\
            RXC J2223.8-0138 & REFLEX   & 0.0906 & 3.86  & 1418.9 & 397.4 & 131.5 & 2.4 \\
            RXC J2218.0-6511 & REFLEX   & 0.0951 & 3.79  & 1408.4 & 418.4 & 129.2 & 2.3 \\
            RXC J2134.2-1328 & REFLEX   & 0.0897 & 3.72  & 1402.2 & 393.2 & 126.8 & 2.3 \\
            RXC J0704.4+6318 & NORAS    & 0.0980 & 3.42  & 1359.6 & 432.0 & 116.6 & 2.1 \\
            RXC J1516.7+0701 & NORAS    & 0.0353 & 3.34  & 1377.2 & 148.9 & 114.1 & 2.1 \\
            RXC J0020.6+2840 & NORAS    & 0.0940 & 3.25  & 1338.7 & 413.2 & 110.8 & 2.0 \\
            RXC J0627.2-5428 & REFLEX   & 0.0506 & 3.23  & 1355.6 & 215.8 & 110.4 & 2.0 \\
            RXC J1257.2-3022 & REFLEX   & 0.0554 & 3.15  & 1341.4 & 237.1 & 107.4 & 1.9 \\
            RXC J0330.0-5235 & REFLEX   & 0.0624 & 2.81  & 1288.4 & 268.4 & 95.8  & 1.7 \\
            RXC J1853.9+6822 & NORAS    & 0.0928 & 2.77  & 1270.6 & 407.6 & 94.6  & 1.7 \\
            RXC J1113.3+0231 & NORAS    & 0.0780 & 2.77  & 1275.6 & 339.2 & 94.4  & 1.7 \\
            A193             & BCS      & 0.0491 & 2.40  & 1228.6 & 209.2 & 82.0  & 1.5 \\
            RXGCC 64         & RXGCC    & 0.0910 & 2.37  & 1207.2 & 399.2 & 81.0  & 1.5 \\
            RXC J1329.7-3136 & REFLEX   & 0.0488 & 2.34  & 1216.9 & 207.9 & 79.7  & 1.4 \\
            RXC J0120.9-1351 & REFLEX   & 0.0519 & 2.27  & 1204.7 & 221.6 & 77.6  & 1.4 \\
            RXC J0057.8-6648 & REFLEX   & 0.0661 & 2.21  & 1187.4 & 285.0 & 75.3  & 1.4 \\
            RXC J2321.4-2312 & REFLEX   & 0.0890 & 2.00  & 1139.6 & 389.9 & 68.1  & 1.2 \\
            RXC J0322.3-4121 & REFLEX   & 0.0643 & 1.95  & 1139.6 & 276.9 & 66.4  & 1.2 \\
            A 602            & BCS      & 0.0611 & 1.92  & 1135.7 & 262.5 & 65.5  & 1.2 \\
            A 2622           & BCS      & 0.0613 & 1.82  & 1116.3 & 263.4 & 62.2  & 1.1 \\
            RXC J2058.2-0745 & REFLEX   & 0.0793 & 1.73  & 1090.2 & 345.1 & 59.0  & 1.1 \\
            RXC J0322.2-5310 & REFLEX   & 0.0797 & 1.63  & 1068.6 & 347.0 & 55.6  & 1.0 \\
            RXGCC 798        & RXGCC    & 0.0765 & 1.52  & 1045.3 & 332.3 & 51.9  & 0.9 \\
            RXGCC 669        & RXGCC    & 0.0528 & 1.52  & 1052.9 & 225.5 & 51.8  & 0.9 \\
            \bottomrule
            \end{tabular}%
        }
    \end{table}

    Similarly to our simulation of Perseus in Section \ref{sec:perseus}, we estimate the luminosity of the DMiP-II component from a simulation injecting $10^6$ CRe. 
    Here, as an illustration, we only consider the case of WIMPs with a mass of 100 TeV decaying to $\tau$ leptons, $W$ bosons and $e$. The goal is to check if the resulting DMiP-II emission scales with the mass of the cluster or the propagation in the ICM modifies this relation. 
    As a reference, the prompt emission (DMiP-I) is directly proportional to the total mass enclosed in the halo.

    \begin{figure}[ht!]
        \centering
        \includegraphics[width=0.48\linewidth]{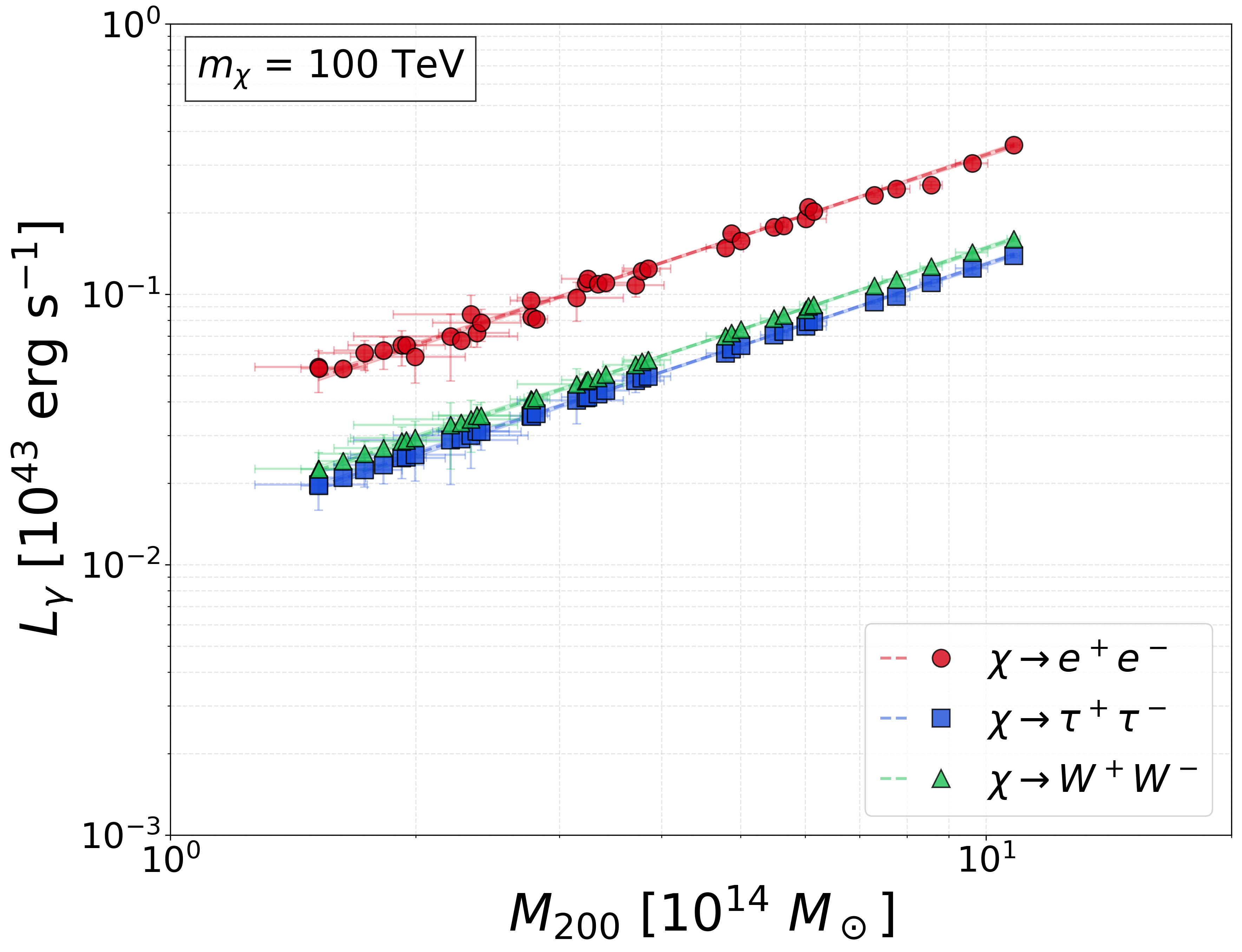}
        \includegraphics[width=0.48\linewidth]{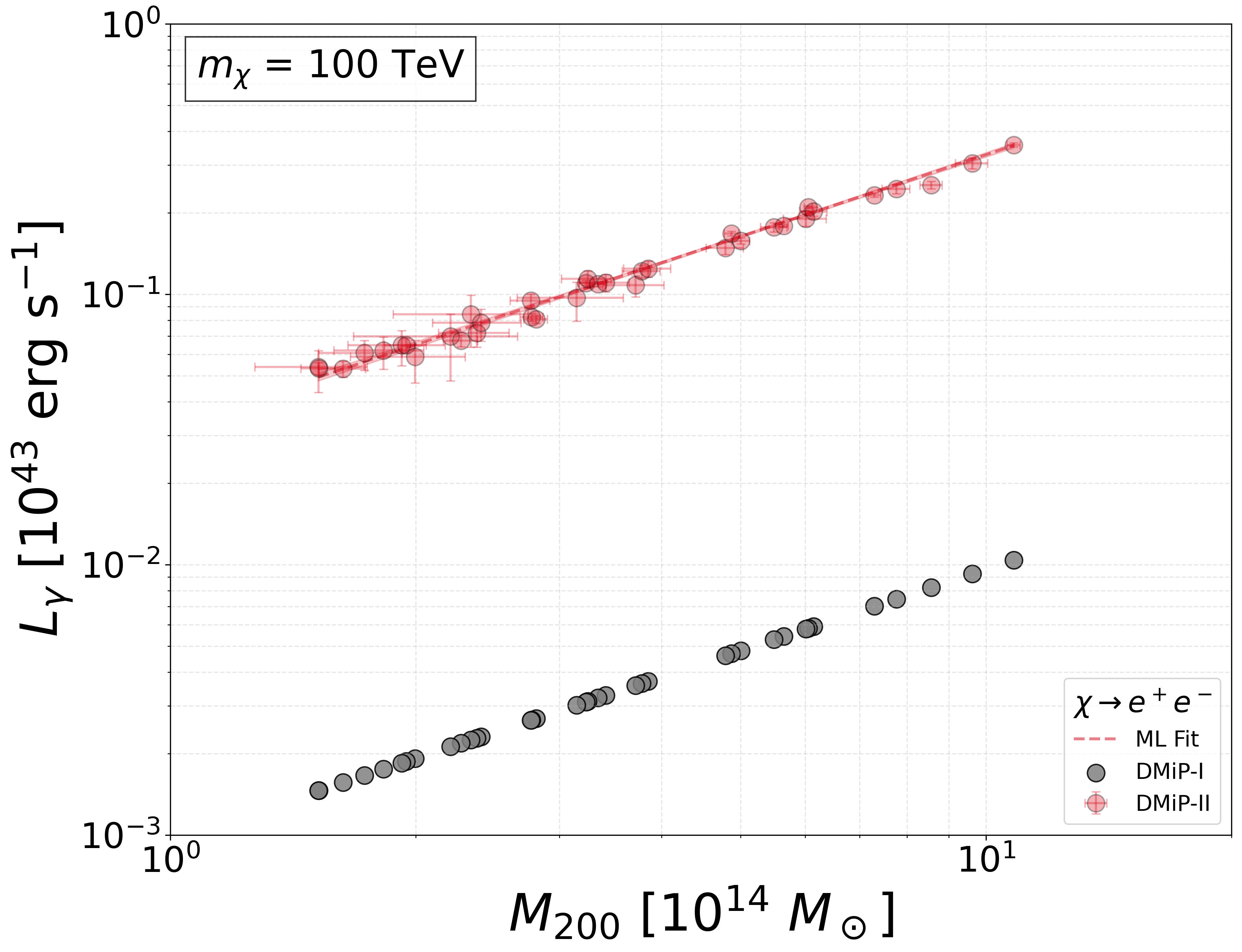}
        \includegraphics[width=0.48\linewidth]{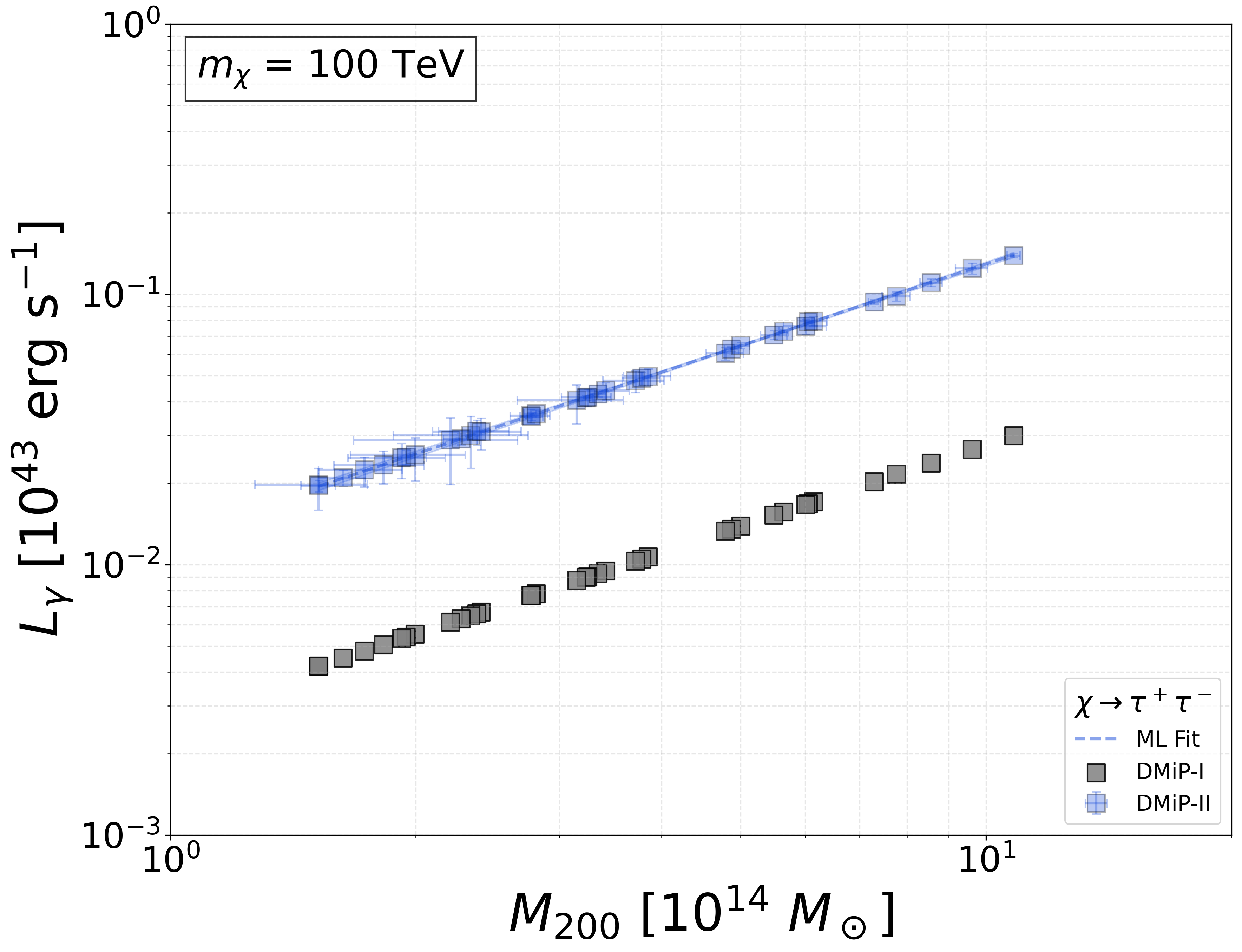}
        \includegraphics[width=0.48\linewidth]{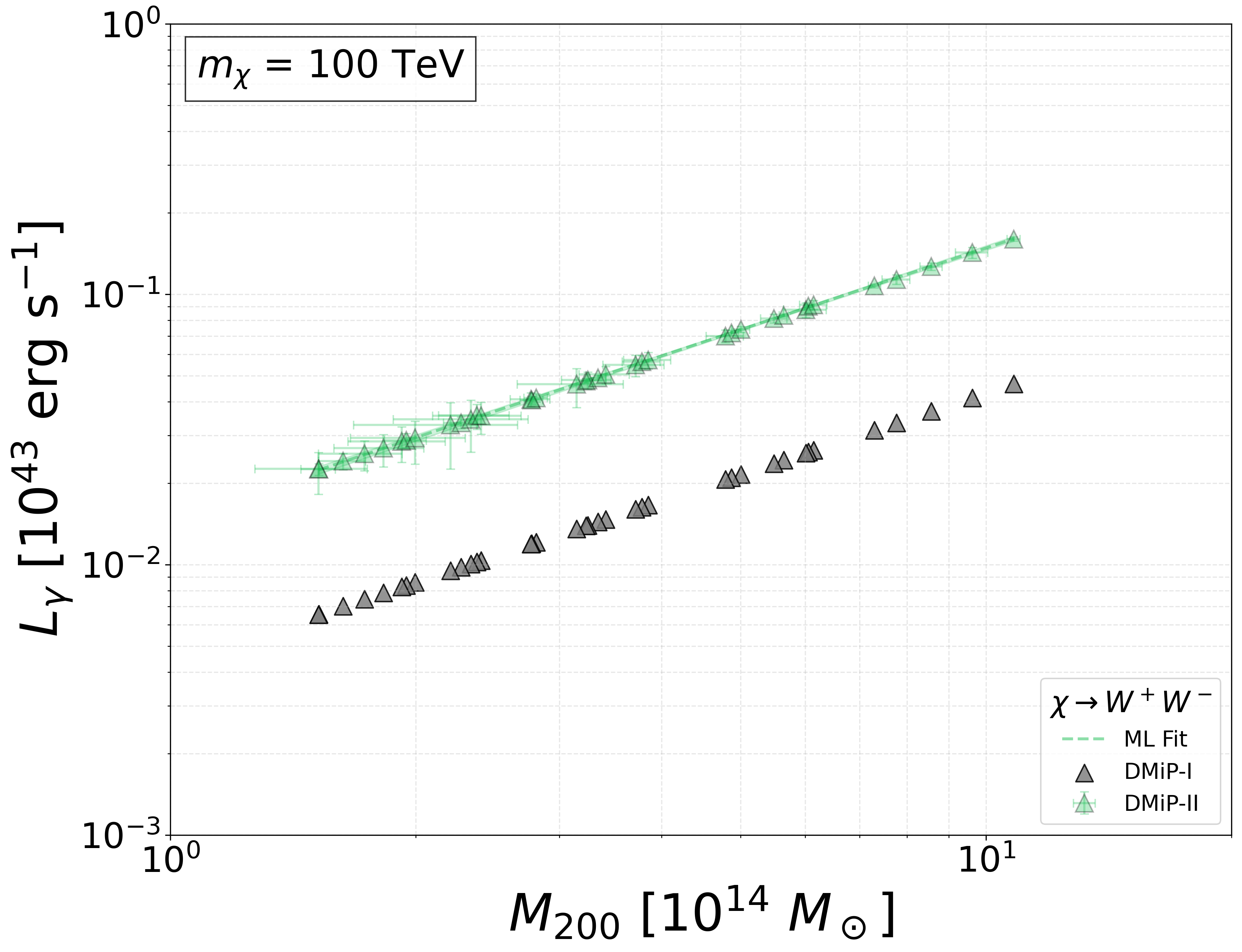}
        \caption{DM-induced luminosity -- $M_{200}$ scaling relation for our representative sample of MCXC-II galaxy clusters (Table \ref{tab:mcxc_sample}), assuming a WIMP with mass $m_\chi = 100~\text{TeV}$ and a decay lifetime $\tau_\chi = 10^{27}~\text{s}$. Top left: luminosity of the DMiP-II component for the decay into $e$ (red circles), $\tau$ leptons (blue squares), and $W$ bosons (green triangles); the corresponding colored lines show the best-fit power law in each case, with the parameters provided in Table \ref{tab:fit_results}. Top right, bottom left, and bottom right: comparison between the DMiP-II (colored symbols) and the prompt DMiP-I (grey symbols) luminosities for the $e$, $\tau$, and $W$ channels, respectively. Dashed lines show the best-fit power law for the DMiP-II component.}
        \label{fig:mass_luminosity}
    \end{figure}

    Figure \ref{fig:mass_luminosity} shows the resulting luminosity of the DMiP-II component $L_\gamma$ after the propagation of electrons injected from the decay of DM particles. The mass uncertainties are taken from the MCXC-II database, whereas the uncertainties on $L_\gamma$ are derived as a relative error based on the cluster's mass uncertainty. For a decay lifetime of $\tau_\chi = 10^{27}~\text{s}$, the DMiP-II luminosity of the clusters in our sample ranges from $L_\gamma \sim 2 \times 10^{41}$ to $\thicksim 3.5 \times 10^{42}~\text{erg}~\text{s}^{-1}$, with the largest values obtained for the decay into $e$, and values a factor of $\thicksim 2$--$3$ lower for the $\tau$ and $W$ channels.
    
    The DM-induced luminosity-mass data points establish a power-law scaling relation ($L_\gamma = A\times M_{200}^\alpha$), characterized by an exponent  $\alpha=1.0$, see Table \ref{tab:fit_results}. We note that, because we only consider one random realization to generate the turbulent magnetic field, the uncertainties, and then the scatter in this scaling relation could be underestimated. A proper, more concise estimate would require to change the seed used to generate the turbulent magnetic field, which would allow to derive a mean DMiP-II emission and associated error. 

    The other three panels of Figure \ref{fig:mass_luminosity} compare the luminosity of the DMiP-II component with that of the prompt DMiP-I emission for each decay channel. For all the clusters in our sample, the DMiP-II luminosity is always larger than the prompt one: by a factor of $\sim 30$ for the decay into $e$, where the prompt emission is strongly suppressed, and by a factor of $\sim 3$--$5$ for the $\tau$ and $W$ channels. Moreover, both components follow parallel scaling relations with the halo mass, so the ratio between them remains approximately constant across the whole sample. This confirms that, at least for the magnetic field model adopted here, the propagation of the electrons in the ICM does not modify the linear scaling with $M_{200}$, and that neglecting the DMiP-II component would underestimate the total DM-induced luminosity of galaxy clusters by up to more than one order of magnitude.

    \begin{table}[htbp]
        \centering
        \label{tab:fit_results}
        \caption{Best-fit parameters obtained  for the scaling relation $L_{\gamma} = A M^{\alpha}$ for a WIMP with mass of $100~\text{TeV}$ for the $e^+e^-$, $\tau^+\tau^-$ and $W^+W^-$ channels for the full representative sample.}
        \begin{tabular}{lcc}
            \toprule
            Channel & Parameter & $m_\chi = 100$ TeV \\
            \midrule
            \multirow{2}{*}{$\chi \to e^+e^-$} 
            & $\alpha$ & $1.01 \pm 0.01$ \\
            & $A$      & $0.0324 \pm 0.0003$ \\
            \midrule
            \multirow{2}{*}{$\chi \to \tau^+\tau^-$} 
            & $\alpha$ & $1.00 \pm 0.01$ \\
            & $A$      & $0.0128 \pm 0.0001$ \\
            \midrule
            \multirow{2}{*}{$\chi \to W^+W^-$} 
            & $\alpha$ & $1.002 \pm 0.012$ \\
            & $A$      & $0.0147 \pm 0.0001$ \\
            \bottomrule
        \end{tabular}
    \end{table}
    
    In Figure \ref{fig:mass_luminosity}, we also observe that the normalization of $L_\gamma$ changes for the different decay channels. This is related to the production efficiency of $e$ in the final states after the decay of WIMPs. For this illustrative science case, we restrict our treatment to decaying DM. Galaxy clusters are traditionally regarded as among the most promising targets for indirect searches for decaying DM, which makes this scenario a natural choice for a first application. A corresponding treatment of annihilation, similar to the one presented in Section \ref{sec:perseus}, will be addressed in future works.

    \section{Summary and conclusions}\label{sec:conclusions}

    In this work, we introduced the public \texttt{CRpropa} plugin  \texttt{elf-Danna-Galac}, a `wizard' to estimate the secondary photon flux obtained from the propagation of DM-induced CRe injected into different astrophysical systems embedded in a DM halo. The \texttt{elf-Danna-Galac} wizard offers a self-consistent, publicly available framework\footnote{See \url{https://github.com/sergiohcdna/elf-danna-galac}} that unifies prompt and secondary DM emissions. Our results further demonstrate that secondaries are crucial in galaxy clusters for the channels considered here, and must be accounted for in future indirect DM searches.

    Using this plugin, and considering only IC scattering off CMB photons for the time being, we computed the SED of the DM-induced emission in the Perseus cluster for a WIMP with a mass of $m_\chi = 100~\text{TeV}$ (Figures \ref{fig:perseus_sed_anna} and \ref{fig:perseus_sed_decay}), and estimated the luminosity of the DMiP-II component for a representative sample of 37 nearby MCXC-II clusters with masses between $10^{14}$ and $10^{15}~M_\odot$ (Figure \ref{fig:mass_luminosity}). For Perseus, the DMiP-II emission extends from MeV energies up to several TeV, reaching $\nu F_\nu \thicksim 10^{-18}$--$10^{-17}~\text{erg}~\text{cm}^{-2}~\text{s}^{-1}$ for annihilation ($\langle\sigma_\chi v\rangle = 3.6\times10^{-26}~\text{cm}^{3}~\text{s}^{-1}$) and $\thicksim 10^{-14}$--$10^{-13}~\text{erg}~\text{cm}^{-2}~\text{s}^{-1}$ for decay ($\tau_\chi = 10^{27}~\text{s}$), depending on the channel. For the cluster sample, the DMiP-II luminosity ranges from $\thicksim 2\times10^{41}$ to $\thicksim 3.5\times10^{42}$~erg~s$^{-1}$ (for $\tau_\chi = 10^{27}$~s), and follows a linear scaling with the mass of the DM halo, $L_\gamma \propto M_{200}^{\alpha}$ with $\alpha \simeq 1.0$ for all considered channels (Table \ref{tab:fit_results}). In all cases, the DMiP-II luminosity is larger than that of the prompt emission, by a factor of $\thicksim 30$ for the decay into $e$ and $\thicksim 3$--$5$ for the $\tau$ and $W$ channels. Since both components scale in the same way with the halo mass, this ratio remains approximately constant across the sample, i.e., the propagation of the electrons in the ICM does not alter the scaling with mass, at least for the magnetic field model adopted here. This scaling relation provides a simple way to estimate the expected DMiP-II emission of other clusters, and to combine several targets in future stacked analyses.

    These results show that the DMiP-II component is far from being a minor correction to the prompt emission. For the $\tau$, $W$ and $b$ channels, the DMiP-II component dominates the SED at energies below $\thicksim 10~\text{GeV}$--$1~\text{TeV}$, depending on the channel, where it exceeds the prompt emission by up to two orders of magnitude, i.e., precisely in the energy window of Fermi-LAT, where no significant DM-induced emission would be expected for such heavy candidates. The $b\bar{b}$ channel is particularly interesting: the hadronization and subsequent decay of charged pions produce a large population of electrons, and the resulting DMiP-II emission forms a broad plateau spanning about four orders of magnitude in energy, from $\thicksim 10~\text{MeV}$ to $\thicksim 100~\text{GeV}$, at a level only a factor of $\sim 5$--$7$ below the peak of the prompt emission. A similar plateau is obtained for the $W$ channel, while for the $\tau$ channel the DMiP-II peak, at $\thicksim 0.1$--$1~\text{TeV}$, is comparable to the prompt emission. Finally, when WIMPs annihilate or decay into $e^+e^-$ pairs, the DMiP-II component dominates the total SED over the whole energy range, from MeV to tens of TeV, exceeding the prompt emission by about one order of magnitude at the peak and by a factor of $\sim 30$ in the total luminosity.

    We conclude that traditional indirect DM searches need to be urgently updated to both include the effects of propagation of DM-induced charged particles and consider a multimessenger approach. Indeed, these important, usually neglected propagation effects represent a very powerful tool for further refining and optimizing current DM search observational strategies, and, in the absence of univocal signals, could lead to an improvement in the constraints to the annihilation cross-section and lifetime of DM candidates with masses at the TeV scale. In particular, gamma-ray observatories operating within the energy range from MeV to tens of TeV such as Fermi-LAT and Imaging Air Cherenkov Telescopes (e.g. MAGIC \cite{abeSearchGammaRaySpectral2023}, H.E.S.S. \cite{aharonianSearchGammaRaySpectral2026}, and the future CTAO \cite{schiavone_2026}) will significantly improve their constraining power of TeV DM candidates.

    Our results complement recent efforts to include the secondary emission in indirect DM searches. Cirelli et al. \cite{cirelliIndirectSearchesRealistic2026} included the secondary emission (IC scattering, bremsstrahlung and in-flight annihilation) of sub-GeV DM candidates using a semi-analytical approach, i.e., a mass range far below the TeV-scale candidates considered here. Aravinthan et al. \cite{aravinthanModelingDarkMatter2025} followed an approach similar to ours, using CRpropa to compute the multiwavelength secondary emission from DM annihilation in dwarf spheroidal galaxies. In such small systems, however, electrons can escape the halo before radiating most of their energy, and the resulting signal strongly depends on the assumed magnetic field and diffusion coefficient, as also found in the radio constraints derived from MeerKAT observations of Reticulum~II~\cite{badenhorstDwarfGalaxyReticulum2026}. In galaxy clusters, instead, the DM-induced electrons lose their energy before escaping the halo, making these systems natural targets for the DMiP-II component, especially for ultra-heavy DM candidates. Indeed, Song et al. \cite{songConstrainingDecayingVery2024} used 14 years of Fermi-LAT data from seven nearby galaxy clusters, including Perseus, to constrain the lifetime of decaying DM with masses from $10^{3}$ up to $10^{16}$~GeV, accounting for the electromagnetic cascades of the prompt gamma rays and electrons/positrons within a homogeneous emission region ($B = 0.3~\mu$G, $R = 3$~Mpc). Our approach complements these results by following the spatial diffusion of the electrons in a turbulent, radially decreasing magnetic field, and by considering both annihilation and decay, as well as the contribution of subhalos. In the same direction, Song et al.~\cite{songSearchHeavyDark2024} showed that including these cascades extends the reach of Fermi-LAT observations of dwarf spheroidal galaxies to DM masses from $10^{3}$ up to $10^{11}~\text{GeV}$. Finally, Martínez López et al. \cite{martinezlopezImpactGammarayPropagation2026} showed that the propagation of the prompt gamma rays from the source to the observer, including pair production on the EBL and the subsequent IC cascade, can modify the expected flux by up to three orders of magnitude for heavy WIMPs. This effect is complementary to the one studied here, which takes place within the DM halo, and its implementation in \texttt{elf-Danna-Galac} is foreseen in future releases.

    Future foreseen improvements of the plugin \texttt{elf-Danna-Galac} are:

    \begin{enumerate}
        \item The implementation of additional interactions of charged particles such as synchrotron radiation and pair annihilation.
        \item A more precise modeling of the magnetic field in galaxy clusters.
        \item The inclusion of the ICM gas.
        \item The implementation of propagation effects of gamma rays (e.g. pair production).
        \item The generation of spatial templates of the total DM-induced gamma-ray emission.
    \end{enumerate}

    Finally, it must be noted that our methodology and tools can be applied to different astrophysical systems, such as dwarf galaxy satellites of the Milky Way and the Galactic halo. Additional particles can also be considered to estimate, for example, the DM-induced spectrum of neutrinos, to be later tested by experiments like IceCube \cite{halzenIndirectSearchDark2009}, Juno \cite{abuslemeJUNOSensitivityAnnihilation2023}, TRIDENT \cite{wangProbingDarkMatter2026}.

    \section*{Acknowledgements}
    
    SHC and HZ were supported by the Natural Science Foundation of China with grant No. 12393853. MASC  were supported by the grants PID2024-155874NB-C21, PID2021-125331NBI00 and CEX2020-001007-S, both funded by MCIN/AEI/10.13039/501100011033 and by “ERDFA way of making Europe”. MASC also acknowledge the MultiDark Network, ref. RED2022-134411-T.

    \bibliographystyle{elsarticle-num}
    \bibliography{biblio}

\end{document}